\documentclass[aps,prab,reprint,superscriptaddress,amsmath,amssymb,floatfix,longbibliography]{revtex4-2}

\usepackage{graphicx}
\usepackage{dcolumn}
\usepackage{bm}
\usepackage{xcolor}
\usepackage[colorlinks=true,linkcolor=blue,citecolor=blue,urlcolor=blue]{hyperref}

\newcommand{\affIHEP}{\affiliation{Institute of High Energy Physics, Chinese Academy of Sciences, Beijing 100049, China}}
\newcommand{\affCSNS}{\affiliation{Spallation Neutron Source Science Center, Dongguan 523803, China}}
\newcommand{\affUCAS}{\affiliation{University of Chinese Academy of Sciences, Beijing 100049, China}}

\newcommand{\cell}[2][c]{\begin{tabular}[t]{@{}#1@{}}#2\end{tabular}}

\begin{document}

\title{Design and Beam Dynamics of Mirror-Symmetric 4-Fold Superperiod Lattices for a 300--600~MeV Compact Scaling Fixed-Field Alternating-Gradient Accelerator}

\author{Bin Wu}
\email[Corresponding author: ]{wubin@ihep.ac.cn}
\affIHEP
\affCSNS

\author{Yan Cui}
\affIHEP
\affCSNS
\affUCAS

\author{Mingyang Huang}
\affIHEP
\affCSNS

\author{Kai Zhou}
\affIHEP
\affCSNS

\author{Hanyang Liu}
\affIHEP
\affCSNS

\author{Shouyan Xu}
\affIHEP
\affCSNS

\author{Zixi Pang}
\affIHEP
\affCSNS

\author{Yuwen An}
\affIHEP
\affCSNS

\author{Yanliang Han}
\affIHEP
\affCSNS

\author{Yong Li}
\affIHEP
\affCSNS

\author{Liangsheng Huang}
\affIHEP
\affCSNS

\author{Jianliang Chen}
\affIHEP
\affCSNS

\author{Sheng Wang}
\affIHEP
\affCSNS

\author{Xiao Li}
\email[Corresponding author: ]{lixiao@ihep.ac.cn}
\affIHEP
\affCSNS

\begin{abstract}
A 4-fold superperiod in a 300--600~MeV compact normal-conducting scaling fixed-field alternating-gradient (FFA) accelerator preserves zero chromaticity while creating meter-scale long straight sections. However, the high magnetic rigidity, tight radial aperture, and peak-field limit ($1.66~\mathrm{T}$) demand a high field index and large spiral angle. These parameters markedly amplify closed-orbit scalloping and vertical beta-beating. Benchmarked against the low-energy FETS-FFA and a 16-cell uniform ring, we compare four F/D polarity arrangements: FD-FD-FD-FD, mirror-FD (FD-FD-DF-DF), FD-DF-DF-FD, and FD-DF-FD-DF. Each is evaluated under 4-family symmetric and 8-magnet independent excitation within a symmetric drift skeleton (equal medium straight sections and a centered short straight section). Linear optics optimization, inverse tune mapping, and geometric scans show that only mirror-FD yields feasible solutions near $\zeta \approx 52^\circ$. By placing like-polarity focusing and defocusing pairs symmetrically across the long and short straight sections, mirror-FD balances magnet loads; the other three topologies fail from azimuthal excitation imbalance. The maximum long straight section is $L_S \le 4.0~\mathrm{m}$ at baseline magnet widths and extends to $4.18~\mathrm{m}$ when magnet widths and spiral angle vary. Releasing mirror-FD to 8-magnet independent excitation enlarges the feasible region and raises the ideal 300~MeV geometric dynamic aperture (DA) from $750\text{--}758$ to $800\text{--}809~\pi\,\mathrm{mm\cdot mrad}$. Under combined 3D field and alignment errors, this 8-magnet lattice retains a median DA of $708~\pi\,\mathrm{mm\cdot mrad}$, well above the asymmetric reference ($342~\pi\,\mathrm{mm\cdot mrad}$). Because its working point lies immediately adjacent to the $Q_x = Q_z$ coupling resonance, roll errors induce pronounced vertical beta-beating and transverse coupling. High-energy 4-fold scaling FFA design therefore requires balancing maximum DA against linear-coupling tolerances.
\end{abstract}

\maketitle

\section{Introduction}\label{sec:intro}

High repetition rate, wide momentum acceptance, and ultra-low beam loss are essential requirements for next-generation high-intensity proton drivers serving spallation neutron sources~\cite{craddock2008,wu2026}. Since the fixed-field alternating-gradient (FFA) accelerator concept was independently proposed in the United States, Japan, and the Soviet Union in the 1950s~\cite{symon1956,ohkawa1953,kolomensky1957,teng1956}, multiple generations of prototypes and operating rings have validated its beam-dynamics principles and enabling hardware technologies~\cite{aiba2000,yonemura2004,berg2008}. Modern FFA architectures broadly fall into three categories: scaling, nonscaling~\cite{trbojevic2005,keil2007,machida2008,machida2012,peach2013,bartnik2020}, and vertical-excursion~\cite{machida2021} designs. In a scaling FFA, the beam is accelerated across the full energy range in static magnetic fields without requiring rapid momentum-tracking pulsed excitation; the midplane vertical magnetic field obeys a strict geometric scaling law~\cite{kolomensky1966}:
\begin{equation}\label{eq:scaling}
B_z(r,\theta) = B_0 \left(\frac{r}{r_0}\right)^k f\!\left(\theta - \tan\zeta \ln\frac{r}{r_0}\right),
\end{equation}
where $B_0$ is the reference magnetic field at the reference radius $r_0$, $k = (r/B_z)(\partial B_z / \partial r)|_{\theta_0}$ is the constant field index defined along lines of constant spiral phase $\theta_0 = \theta - \tan\zeta \ln(r/r_0)$, $\zeta$ is the logarithmic spiral angle, and $f(\theta_0)$ is a periodic azimuthal field profile. Equation~(\ref{eq:scaling}) guarantees geometric similarity of closed orbits at all momenta, yielding zero chromaticity for the horizontal and vertical betatron tunes $(Q_x, Q_z)$ in the ideal scaling limit and thereby preventing momentum-driven resonance crossings and beam loss during rapid acceleration. When fringe-field perturbations or local geometric deviations in real magnets introduce near-scaling departures, analytical and numerical tune-compensation methods have also been established~\cite{hajtahar2020}.

Under normal-conducting magnet technology and cost constraints for high-intensity drivers, however, pushing scaling FFAs into the several-hundred-MeV regime encounters tightly coupled limits among the peak magnetic field, radial aperture, and vertical focusing strength. For a 600~MeV proton beam, the magnetic rigidity reaches $B\rho \approx 4.07~\mathrm{T\cdot m}$. Because the momentum ratio and closed-orbit radii scale approximately as $r_{\max}/r_{\min} \approx (p_{\max}/p_{\min})^{1/(k+1)}$, confining the total radial excursion $\Delta r_{\mathrm{total}}$ within a compact vacuum chamber and magnet radial width requires a high field index ($k \gtrsim 7$). This, in turn, demands a steep logarithmic spiral angle ($\zeta \ge 46^\circ$) to supply sufficient spiral-edge vertical focusing and keep the maximum vertical beta function $\beta_{z,\max}$ within the available magnet gap. As a representative high-energy benchmark, the 16-cell uniform spiral FD ring proposed for the China Spallation Neutron Source Phase-II (CSNS-II) upgrade~\cite{wu2026} achieves $\Delta r_{\mathrm{total}} = 0.7972~\mathrm{m}$, $B_{\mathrm{peak}} = 1.6385~\mathrm{T}$, $\beta_{z,\max} = 6.6979~\mathrm{m}$, and an ideal geometric dynamic aperture (DA) of $2068.1\text{--}2084.4~\pi\,\mathrm{mm\cdot mrad}$ within the engineering envelope ($B_{\mathrm{peak}} \le 1.66~\mathrm{T}$ along the closed orbit, $\Delta r_{\mathrm{total}} \le 0.80~\mathrm{m}$, and $\beta_{z,\max} \le 8.00~\mathrm{m}$). Yet the effective-field-boundary (EFB) drift length between adjacent cells in that uniform ring is only $2.199~\mathrm{m}$. Once coil end windings, magnet yokes, and vacuum flanges are accounted for, the remaining free space cannot accommodate conventional $\mathrm{H}^-$ stripping-foil injection bump, multi-gap rf cavities, and fast extraction systems. Extending the longest EFB straight section $L_S$ to $3.4\text{--}4.0~\mathrm{m}$ without sacrificing ring compactness is therefore a central lattice-design challenge for high-energy, high-intensity scaling FFAs.

Building on the scaling lattice concept with reverse bending and spiral-edge focusing~\cite{machida2017}, regrouping uniform cells into a 4-fold superperiod is a natural strategy for creating meter-scale drifts. Each $90^\circ$ sector retains four FD cells, while drift angles are redistributed into one long straight section (LS), two medium straight sections (MS), and one short straight section (SS). The 3--12~MeV FETS-FFA design for ISIS-II adopts an asymmetric 4-fold layout (FD-FD-FD-FD) with a comparable field index ($k = 7.46$), in which all eight magnets in each $90^\circ$ sector are powered independently~\cite{fetsffa2025}. Although the long-straight-section fraction of the ring circumference in FETS-FFA (approximately 5\%--6\%) resembles the high-energy requirement, FETS-FFA operates at low magnetic rigidity ($B\rho \le 0.50~\mathrm{T\cdot m}$), a moderate spiral angle ($\zeta = 30^\circ$), and relaxed limits on relative radial excursion ($\Delta r_{\mathrm{total}}/r \approx 15.6\%$), peak field ($1.16~\mathrm{T}$), and vertical beta function ($\beta_{z,\max} = 1.96~\mathrm{m}$). When this asymmetric layout is directly extrapolated to the 300--600~MeV regime ($B\rho = 2.695\text{--}4.066~\mathrm{T\cdot m}$, $\Delta r_{\mathrm{total}}/r \lesssim 6.9\%$) under tight peak-field and radial-aperture limits, the steep $(r/r_0)^k$ radial scaling sharply amplifies superperiod orbit scalloping. This induces severe azimuthal magnet-load imbalance and vertical $\beta_z$ beating. The underlying geometric cause is that orienting all four cells identically along the azimuth produces unlike-polarity magnet pairs across both the long and short straight sections (D--LS--F and D--SS--F). This breaks local reflection symmetry about the straight-section midpoints, forces independent excitation of all eight magnets per sector, and eliminates any intrinsic mechanism to counteract unidirectional load imbalance. To resolve this structural limitation without altering the total cell count or basic drift skeleton, we reverse the polarity of the last two cells in each $90^\circ$ sector to D--F. This forms a doubly mirror-symmetric 4-fold superperiod layout termed mirror-FD (FD-FD-DF-DF). It places like-polarity magnet pairs across both the long and short straight sections (F--LS--F and D--SS--D), halving the number of independent magnet families from eight to four, mitigating azimuthal excitation imbalance, and restoring linear-optics feasibility at high energy.

To systematically evaluate how magnet-polarity ordering and excitation degrees of freedom govern high-energy 4-fold superperiod performance, we benchmark against both the low-energy FETS-FFA and the high-energy 16-cell uniform ring and compare four 4-fold polarity topologies (FD-FD-FD-FD, mirror-FD, FD-DF-DF-FD, and FD-DF-FD-DF) under 4-family symmetric and 8-magnet independent excitation. Combining fixed- and free-field-index linear optics optimization, inverse tune mapping, magnet-geometry parameter scans, and 3D particle tracking, we quantitatively establish the linear feasibility domain, upper bound on the long straight section, and dynamic-aperture error tolerances under high-energy engineering constraints. The remainder of this paper is organized as follows: Section~\ref{sec:model} introduces the magnetic-field model, topology definitions, engineering constraints, and dual-benchmark validation; Sec.~\ref{sec:fixed_k} analyzes the fixed-field-index feasibility domain and azimuthal imbalance mechanisms; Sec.~\ref{sec:free_k} examines the feasibility boundaries under free field index and geometric variations; Sec.~\ref{sec:nonlinear} evaluates dynamic aperture, particle-loss mechanisms, and 3D engineering error tolerances; and Sec.~\ref{sec:conclusions} summarizes the conclusions.

\section{Physical Model, Topology Definitions, and Numerical Validation}\label{sec:model}

\subsection{Global Ring Geometry, Superperiod Field, and Topological Symmetry}\label{sec:model_geom}

\begin{figure*}[tbp]
\centering
\includegraphics[width=\textwidth]{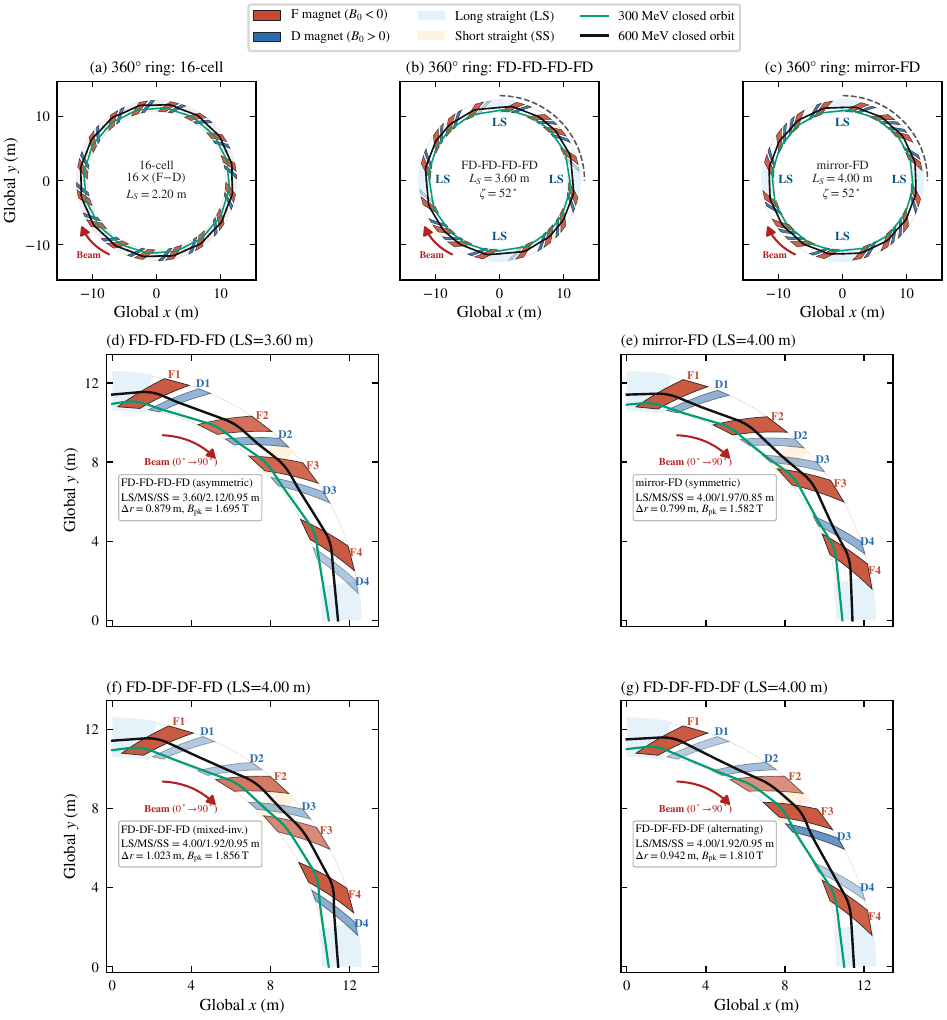}
\caption{Global magnet layouts and Fixfield 300/600~MeV closed orbits for the 16-cell baseline ring and the four 4-fold superperiod topologies (all physical integrations are performed in a standard right-handed cylindrical coordinate system, displayed here in a compass-style top-down projection with $\theta = 0^\circ$ at the top and azimuth increasing clockwise). (a)--(c) Equal-scale comparison of full-ring layouts for the 16-cell baseline ring, asymmetric FD-FD-FD-FD ($L_S = 3.60~\mathrm{m}$), and mirror-symmetric mirror-FD ($L_S = 4.00~\mathrm{m}$); (d)--(g) comparison of the azimuthal F/D polarity sequence and 600~MeV closed-orbit excursion across the $0^\circ\text{--}90^\circ$ first quadrant for the four 4-fold topologies: FD-FD-FD-FD, mirror-FD, mixed-inverted FD-DF-DF-FD, and alternating-inverted FD-DF-FD-DF.}
\label{fig:1}
\end{figure*}

\begin{figure*}[tbp]
\centering
\includegraphics[width=\textwidth]{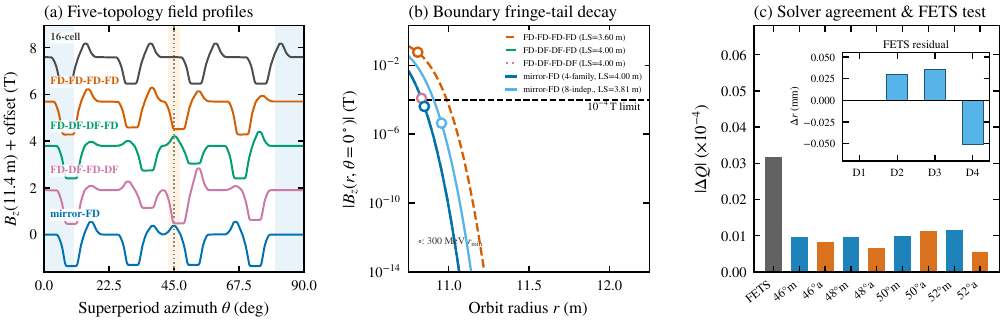}
\caption{Midplane magnetic-field profiles, element-boundary fringe-field decay, and solver cross-validation across the five topologies. (a) Vertical magnetic-field profiles along a $90^\circ$ superperiod at $r = 11.4~\mathrm{m}$ for the 16-cell baseline (gray) and the four 4-fold topologies (FD-FD-FD-FD in orange, FD-DF-DF-FD in green, FD-DF-FD-DF in purple, and mirror-FD in blue, vertically offset for clarity); (b) radial decay of the residual boundary field $|B_z(r, \theta = 0^\circ)|$ at the $\theta = 0^\circ$ interface, with the dashed line marking the $10^{-4}~\mathrm{T}$ threshold and open circles indicating the 300~MeV minimum closed-orbit radius $r_{\min}$ of each design; (c) agreement in full-ring betatron tunes between explicit RK4 optics integration and Fixfield ($|\Delta Q| < 3.6 \times 10^{-6}$), with the inset showing the FETS-FFA Table~2.13 extremal-radius residuals ($\le 0.051~\mathrm{mm}$).}
\label{fig:2}
\end{figure*}

All explicit fourth-order Runge--Kutta (RK4) integrations and Fixfield tracking simulations in this work are performed in a standard right-handed cylindrical coordinate system $(r,\theta,z)$. Here the $z$ axis points vertically upward, the azimuth $\theta$ increases counterclockwise, and protons circulate in the $r\text{--}\theta$ midplane. For visual clarity, Fig.~\ref{fig:1} adopts a compass-style top-down projection with $\theta = 0^\circ$ at the top and azimuth increasing clockwise; scalar closed orbits and Twiss parameters are identical in both representations. The uniform 16-cell baseline ring consists of 16 identical F--D cells separated by equal $2.20~\mathrm{m}$ drift spaces [Fig.~\ref{fig:1}(a)]. To create meter-scale long straight sections, the 4-fold superperiod reorganizes each $90^\circ$ sector into the sequence LS/2--Cell~1--MS--Cell~2--SS--Cell~3--MS--Cell~4--LS/2 [Figs.~\ref{fig:1}(b) and \ref{fig:1}(c)]. Within this drift skeleton, we investigate four F/D polarity arrangements and two excitation modes, yielding six distinct configurations [Figs.~\ref{fig:1}(d)--\ref{fig:1}(g) and Fig.~\ref{fig:2}(a)]. The conventional asymmetric configuration, FD-FD-FD-FD, cascades four identically oriented cells. This creates unlike-polarity interfaces across both the long and short straight sections (D4--LS--F1 and D2--SS--F3); lacking reflection symmetry about the drift midpoints, it requires 8-magnet independent excitation. Reversing the last two cells produces mirror-FD (FD-FD-DF-DF), which forms a like-polarity focusing pair across the long straight section (F4--LS--F1) and a like-polarity defocusing pair across the short straight section (D2--SS--D3). In spiral phase $\theta_0$, the resulting field distribution is mirror-symmetric about both the LS and SS midpoints ($\theta_0 = 0^\circ/90^\circ$ and $45^\circ$). Because all magnets retain the same sign of the spiral angle $\zeta$, these symmetry axes shift azimuthally by $\tan\zeta \ln(r/r_0)$ at any fixed radius $r \ne r_0$. For mirror-FD, we compare both 4-family symmetric excitation (enforcing $B_{0,\mathrm{F4}} = B_{0,\mathrm{F1}}$, $B_{0,\mathrm{D4}} = B_{0,\mathrm{D1}}$, $B_{0,\mathrm{F3}} = B_{0,\mathrm{F2}}$, and $B_{0,\mathrm{D3}} = B_{0,\mathrm{D2}}$) and 8-magnet independent excitation within the same geometric skeleton. To test alternative cell-inversion combinations, we also examine mixed-inverted FD-DF-DF-FD (reversing only the middle two cells) and alternating-inverted FD-DF-FD-DF (reversing cells 2 and 4). The former creates like-polarity pairs only across the two medium straight sections (D1--MS--D2 and F3--MS--F4) while leaving unlike-polarity pairs across LS and SS (D4--LS--F1 and F2--SS--D3). It therefore uses 8-magnet independent excitation. The latter shares double mirror symmetry about the LS and SS midpoints. Unlike mirror-FD, however, it places like-polarity focusing pairs across both LS and SS (F4--LS--F1 and F2--SS--F3) and moves the defocusing pairs to the two medium straight sections (D1--MS--D2 and D3--MS--D4). Accordingly, both its 4-family symmetric and 8-magnet independent excitation modes are evaluated. Unless otherwise stated, all optimizations and analyses below assume this symmetric drift skeleton (equal medium straight sections and a centered short straight section). Relaxing drift symmetry or exhaustively enumerating all remaining polarity permutations lies outside the scope of this paper.

Within a single $90^\circ$ superperiod ($\theta \in [0^\circ, 90^\circ]$), the midplane vertical magnetic field is modeled as the superposition of eight magnets with fifth-order polynomial Enge fringe-field falloffs~\cite{lagrange2021,enge1967}:
\begin{equation}\label{eq:enge}
\begin{split}
B_z(r,\theta) = \sum_{i=1}^{8} B_{0,i} \left(\frac{r}{r_0}\right)^k
&\bigl[1 + \exp P(d_{\mathrm{ent},i})\bigr]^{-1} \\
&\times \bigl[1 + \exp P(d_{\mathrm{exit},i})\bigr]^{-1},
\end{split}
\end{equation}
where $P(d) = \sum_{n=0}^{5} C_n d^n$, $d_{\mathrm{ent},i} = (r_0/\lambda)(\theta_{\mathrm{ent},i} - \theta_0)$, $d_{\mathrm{exit},i} = (r_0/\lambda)(\theta_0 - \theta_{\mathrm{exit},i})$, $\theta_{\mathrm{ent},i}$ and $\theta_{\mathrm{exit},i}$ are the entrance and exit EFB spiral-phase angles of the $i$th magnet, $\theta_0 = \theta - \tan\zeta \ln(r/r_0)$ (with all angles in Eq.~(\ref{eq:enge}) expressed in radians), and $\lambda$ is the characteristic fringe-field decay length at the reference radius $r_0$. Holding the dimensionless ratio $r_0/\lambda$ constant scales the fringe-field extent proportionally with radius, thereby strictly preserving the geometric scaling law of Eq.~(\ref{eq:scaling}). Following Fixfield's continuous-superperiod modeling convention, each $90^\circ$ sector is assembled as a single continuous eight-magnet element that preserves full fringe-field overlap between adjacent magnets (particularly inside the narrow inter-magnet gaps and the SS), placing an element interface only at the LS midpoint ($\theta = 0^\circ/90^\circ$). Because $r_0 = 12.0~\mathrm{m}$ lies near the high-energy outer edge, the spiral trajectories of magnets shift most strongly toward $\theta = 0^\circ$ at the low-energy inner orbit; we therefore verify the maximum residual field at the interface across the entire closed-orbit radial range to prevent fringe-field truncation:
\begin{equation}\label{eq:bdry}
B_{\mathrm{bdry}} = \max_{r \in [r_{\min}, r_{\max}]} \left| B_z(r, \theta = 0^\circ) \right| < 10^{-4}~\mathrm{T}.
\end{equation}

For a given topology, the geometric framework defined by the straight-section angular allocation $(\theta_{\mathrm{LS}}, \theta_{\mathrm{MS}}, \theta_{\mathrm{SS}})$, spiral angle $\zeta$, and unit-cell characteristic angular widths $(\theta_F, \theta_D, \theta_S)$ (representing the effective angular widths of the F and D magnets and the intra-cell F--D gap, respectively) is referred to as the ``lattice skeleton.'' Its drift angles satisfy the sector-closure condition:
\begin{equation}\label{eq:closure}
\theta_{\mathrm{LS}} + 2\theta_{\mathrm{MS}} + \theta_{\mathrm{SS}} = 90^\circ - 4(\theta_F + \theta_D + \theta_S).
\end{equation}
The baseline fixed-width geometry adopts the parameters of the high-energy reference ring~\cite{wu2026}: $r_0 = 12.0~\mathrm{m}$, $\theta_F = 5.908304^\circ$, $\theta_D = 2.954152^\circ$, and $\theta_S = 2.387544^\circ$ (a total magnet-plus-gap span of $45^\circ$, leaving $45^\circ$ on the right-hand side of Eq.~(\ref{eq:closure})), together with $\lambda = 0.3~\mathrm{m}$ and $C = (0, 2.8, -1.8, 1.5, 0, 0)$. When the magnet angular widths are released in the geometric parameter scans and wide-domain joint optimizations of Sec.~\ref{sec:free_k_wide}, $\theta_{\mathrm{MS}}$ is adjusted self-consistently according to the general closure relation Eq.~(\ref{eq:closure}). To conservatively evaluate the available free space on the low-energy inner side, all straight-section EFB arc lengths in this paper are quoted at $r_{\mathrm{ref}} = 11.2~\mathrm{m}$, near the injection radius. In the right-handed cylindrical coordinate system defined above, the Lorentz force $\mathbf{F} = q\mathbf{v} \times \mathbf{B} = e v B_z \mathbf{e}_r$ dictates that the main focusing (F) magnets take a negative reference field ($B_0 < 0$) to bend protons inward. They provide horizontal focusing and vertical body defocusing through $|B_z| \propto (r/r_0)^k$. Conversely, the reverse-bending (D) magnets take $B_0 > 0$, providing horizontal defocusing and vertical body focusing while enhancing spiral-edge vertical focusing by increasing the magnetic field flutter~\cite{machida2017}.

\subsection{Engineering Constraints, Integration Verification, and Dual-Benchmark Validation}\label{sec:model_val}

Across the 300--600~MeV proton operating range (magnetic rigidity $2.695\text{--}4.066~\mathrm{T\cdot m}$), a compact normal-conducting scaling FFA must simultaneously satisfy a set of hard engineering constraints (summarized in Table~\ref{tab:1}): a total radial excursion $\Delta r_{\mathrm{total}} = r_{\max} - r_{\min} \le 0.80~\mathrm{m}$ with the closed orbit confined entirely within the radial window $[10.8, 12.5]~\mathrm{m}$; a peak magnetic field along the closed orbit not exceeding $B_{\mathrm{peak}} \le 1.66~\mathrm{T}$; a maximum vertical beta function $\beta_{z,\max} \le 8.00~\mathrm{m}$ across the superperiod (preferred target $\le 7.50~\mathrm{m}$); a full-energy betatron tune excursion $|\Delta Q_{x,z}| \le 0.02$; straight-section EFB arc lengths satisfying $L_S \ge 3.40~\mathrm{m}$, $S_S \ge 0.80~\mathrm{m}$, and $L_S > M_S > S_S$; and the boundary residual-field criterion of Eq.~(\ref{eq:bdry}). To quantify superperiod orbit ripple, we define the closed-orbit scalloping amplitude at a given kinetic energy $E$ as $\Delta r_{\mathrm{sc},E} = \max_{\theta} r_E(\theta) - \min_{\theta} r_E(\theta)$.

\begin{table*}[tb]
\caption{Engineering thresholds for the high-energy compact normal-conducting FFA and independent 3D Fixfield validation against the CSNS-II 16-cell high-energy baseline~\cite{wu2026} and the FETS-FFA low-energy benchmark~\cite{fetsffa2025}.}
\label{tab:1}
{\small\setlength{\tabcolsep}{2.4pt}
\begin{ruledtabular}
\begin{tabular}{lccccccccc}
\cell[l]{Benchmark /\\Metric} & \cell{Energy\\(MeV)} & \cell{$\zeta$\\(deg)} & \cell{$L_S / M_S / S_S$\\(m)} & \cell{Radial range\\$r$ (m)} & \cell{$\Delta r_{\mathrm{total}}$\\(m)} & \cell{$B_{\mathrm{peak}}$\\(T)} & \cell{$\beta_{z,\max}$\\(m)} & \cell{$(Q_x, Q_z)$,\\$\Delta Q$} & \cell{Ideal DA\\($\pi\,\mathrm{mm\cdot mrad}$)} \\
\colrule
\cell[l]{High-energy\\limits} & 300--600 & $\ge 46.08$ & \cell{$\ge 3.40 / > S_S$\\$/ \ge 0.80$} & $[10.8, 12.5]$ & $\le 0.80$ & $\le 1.66$ & \cell{$\le 8.00$\\($7.50^{\dagger}$)} & $|\Delta Q| \le 0.02$ & $\ge 1000$ \\
\cell[l]{16-cell\\baseline} & 300--600 & 46.081 & $2.20 / 2.20 / 2.20$ & $[11.19, 11.99]$ & 0.7972 & 1.6385 & 6.6979 & \cell{$(3.154, 2.455)$,\\$(0, 0)$} & $2068.1\text{--}2084.4$ \\
\cell[l]{FETS-FFA\\benchmark} & 3--12 & 30.000 & $1.39 / 0.80 / 0.40$ & $[3.59, 4.20]$ & 0.6086 & $1.1610^{*}$ & 1.9565 & \cell{$(3.411, 3.390)$,\\$(0, -10^{-6})$} & $835.9\text{--}843.8^{\ddagger}$ \\
\end{tabular}
\end{ruledtabular}}
\vspace{2pt}\raggedright\footnotesize
$^{\dagger}$~Preferred $\beta_{z,\max}$ target; $^{*}$~Peak $|B_z|$ along the 12~MeV closed orbit; $^{\ddagger}$~3~MeV geometric DA evaluated with the unified numerical aperture cutoff ($|z| \le 0.25~\mathrm{m}$); Ref.~\cite{fetsffa2025} reports a normalized DA of $51~\pi\,\mathrm{mm\cdot mrad}$ (corresponding to a geometric aperture of approximately $637~\pi\,\mathrm{mm\cdot mrad}$ at $\beta\gamma = 0.080031$).
\end{table*}

Linear optics optimization and tune-manifold mapping are carried out within the Courant--Snyder formalism~\cite{courant1958}. Closed orbits and linear Twiss parameters are first computed via explicit RK4 integration. Representative solutions are then independently verified in the 3D tracking code Fixfield using a second-order off-midplane Enge field expansion for closed orbits, tunes, and point-by-point $\beta$ functions. All ideal geometric DA evaluations and 3D error-tolerance studies are performed uniformly in Fixfield using a sixth-order off-midplane Enge field expansion over 1000 physical turns. The stability boundary is determined via simultaneous bisection of the horizontal and vertical geometric emittances. Tracking adopts the vertical numerical cutoff of Ref.~\cite{wu2026} ($|z| \le 0.25~\mathrm{m}$) and a radial numerical window extending $\pm 0.45~\mathrm{m}$ beyond each lattice's closed-orbit envelope. This isolates the intrinsic nonlinear dynamical stability domain from specific mechanical aperture constraints.

Solver cross-validation and boundary-field decay results are presented in Figs.~\ref{fig:2}(b) and \ref{fig:2}(c) and Table~\ref{tab:1}. Across all tested lattices, full-ring tunes computed by explicit RK4 integration and Fixfield agree to within $3.6 \times 10^{-6}$ [Fig.~\ref{fig:2}(c)]. The $\theta = 0^\circ$ boundary residual-field decay curves in Fig.~\ref{fig:2}(b) confirm that representative mirror-FD solutions remain well below $10^{-4}~\mathrm{T}$ throughout their actual closed-orbit radial range $[r_{\min}, r_{\max}]$. Owing to its shorter long straight section, the asymmetric FD-FD-FD-FD solution ($L_S = 3.60~\mathrm{m}$) slightly intercepts the boundary fringe tail ($5.7 \times 10^{-2}~\mathrm{T}$) on the low-energy inner orbit. However, 3D verification confirms that its full-energy tune excursion is only $(-0.32, +1.05) \times 10^{-3}$, leaving its linear-optics infeasibility conclusion unaffected. Furthermore, independent reproduction of the low-energy 4-fold benchmark FETS-FFA~\cite{fetsffa2025} matches the extremal closed-orbit radii of all four doublets at 12~MeV in Table~2.13 of Ref.~\cite{fetsffa2025} to within $0.051~\mathrm{mm}$, and yields a 3~MeV geometric DA of $835.9\text{--}843.8~\pi\,\mathrm{mm\cdot mrad}$ (Table~\ref{tab:1}). Complete step-size convergence tests and residuals across all 16 working points are documented in Appendix~\ref{app:fets}.

\section{Fixed-Field-Index Multi-Objective Evolutionary Optimization and Topological Feasibility Boundaries}\label{sec:fixed_k}

\subsection{Multi-Objective Optimization and Feasibility Phase Diagrams at Fixed Field Index}\label{sec:fixed_k_moea}

At the baseline magnet angular widths ($\theta_F = 5.908304^\circ$, $\theta_D = 2.954152^\circ$, $\theta_S = 2.387544^\circ$) and the high-energy reference field index $k = 7.251713$, we performed a systematic parameter scan of all six topology and excitation configurations defined in Sec.~\ref{sec:model_geom} using multi-objective evolutionary algorithms~\cite{deb2002,deb2014}. To ensure a fair comparison, all configurations shared identical random seeds, optimization budgets, and excitation bounds. Each skeleton used a population size of 200 over 60 generations, supplemented by multi-start local convergence checks. The scan covered 35 representative geometric skeletons across $L_S \in [3.6, 4.2]~\mathrm{m}$, $S_S \in [0.80, 1.15]~\mathrm{m}$, and $\zeta \in [46.081^\circ, 52^\circ]$, under both compact and expanded excitation search boxes. The optimization simultaneously minimized three objectives---total radial excursion, peak magnetic field, and maximum vertical beta function $(\Delta r_{\mathrm{total}}, B_{\mathrm{peak}}, \beta_{z,\max})$---and evaluated distance to the feasible domain via a normalized constraint violation $V(\mathbf{x})$:
\begin{multline}\label{eq:violation}
V(\mathbf{x}) = \frac{[\Delta r_{\mathrm{total}} - 0.80]_{+}}{0.80} + \frac{[B_{\mathrm{peak}} - 1.66]_{+}}{1.66} \\
+ \frac{[\beta_{z,\max} - 8.00]_{+}}{8.00} + \frac{[10.8 - r_{\min}]_{+} + [r_{\max} - 12.5]_{+}}{0.80},
\end{multline}
where $[u]_{+} = \max(0, u)$; all hard engineering constraints are satisfied simultaneously if and only if $V(\mathbf{x}) = 0$.

\begin{figure*}[tb]
\centering
\includegraphics[width=\textwidth]{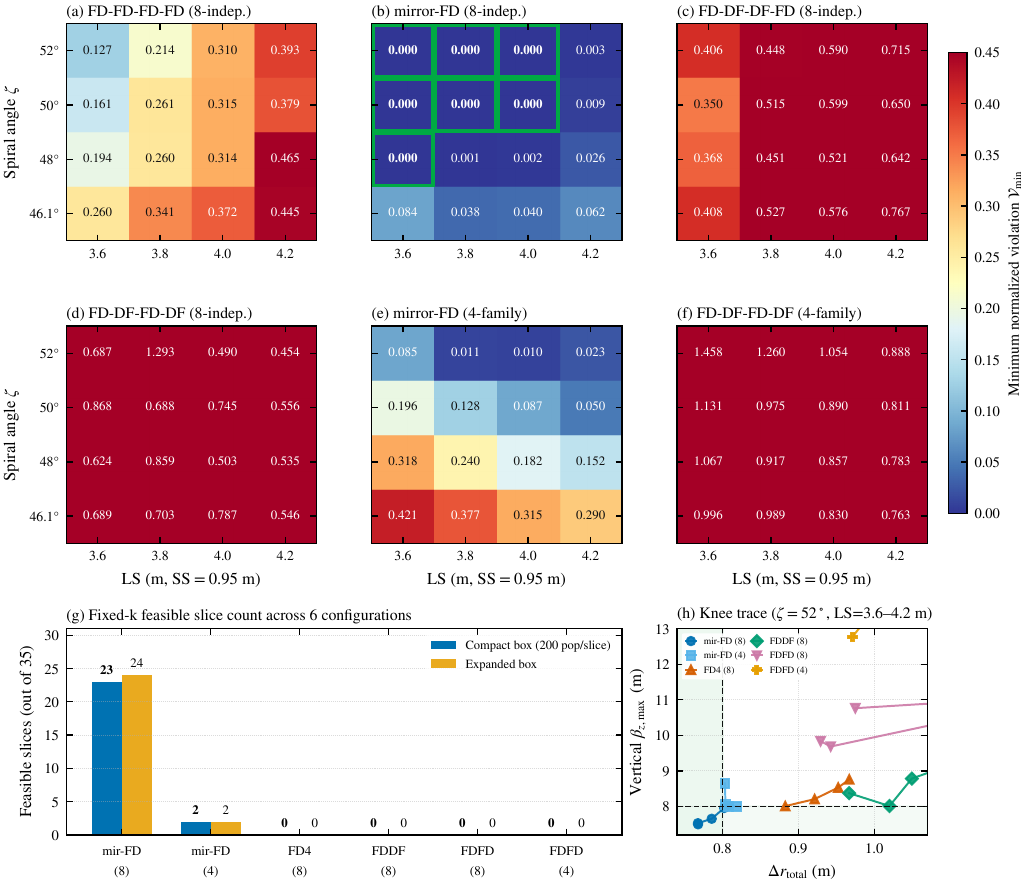}
\caption{Multi-objective optimization feasibility maps and statistics for the six topology and excitation configurations at fixed field index $k = 7.251713$. (a)--(f) Minimum normalized violation $V_{\min}$ on the $S_S = 0.95~\mathrm{m}$ slice under the compact excitation box (green frames highlight feasible skeletons); (g) comparison of feasible skeleton counts out of 35 for the compact and expanded boxes; (h) evolution of the optimal $(\Delta r_{\mathrm{total}}, \beta_{z,\max})$ trajectory at $\zeta = 52^\circ$ and $S_S = 0.95~\mathrm{m}$ as $L_S$ increases from $3.6~\mathrm{m}$ to $4.2~\mathrm{m}$.}
\label{fig:3}
\end{figure*}

Figures~\ref{fig:3}(a)--\ref{fig:3}(f) map the minimum normalized violation $V_{\min}$ across the $S_S = 0.95~\mathrm{m}$ slice under the compact excitation box, and Fig.~\ref{fig:3}(g) summarizes the number of feasible skeletons out of 35 under both search boxes. The topological separation in feasibility is stark: conventional asymmetric FD-FD-FD-FD, mixed-inverted FD-DF-DF-FD, and alternating-inverted FD-DF-FD-DF (under both 4-family symmetric and 8-magnet independent excitation) yield zero feasible solutions across all 35 geometric skeletons and both search boxes (0/35). Only the doubly mirror-symmetric mirror-FD topology attains a linear feasibility domain. Under strict 4-family symmetric excitation, mirror-FD achieves 2/35 feasible skeletons in both the compact and expanded boxes, localized near $\zeta = 52^\circ$ and $L_S = 4.0~\mathrm{m}$. Releasing all eight magnets within the mirror-symmetric skeleton to independent excitation expands the feasible count to 23/35 (compact box) and 24/35 (expanded box), forming a continuous band over $\zeta = 48^\circ\text{--}52^\circ$ and $L_S = 3.6\text{--}4.0~\mathrm{m}$. Once the long straight section is extended to $L_S = 4.20~\mathrm{m}$, however, even 8-magnet independent mirror-FD rises to $V_{\min}$ values of $0.003\text{--}0.062$, and all six configurations revert to the infeasible regime at fixed $k$.

\subsection{3D Linear Optics Verification and Azimuthal Excitation Imbalance Mechanism}\label{sec:fixed_k_optics}

To eliminate any approximation bias from explicit RK4 linear optics, Table~\ref{tab:2} summarizes the independent 3D Fixfield verification (second-order off-midplane expansion evaluated at both the 300 and 600~MeV endpoints) for representative solutions of each configuration. For the subsequent nonlinear comparisons, the strict 4-family feasible solution at $L_S = 4.00~\mathrm{m}$ and the asymmetric near-feasible reference at $L_S = 3.60~\mathrm{m}$ are designated M4-ref and A8-ref, respectively.

\begin{table*}[tb]
\caption{Independent 3D Fixfield linear-optics verification (evaluated at both 300 and 600~MeV) for representative solutions of the six configurations at fixed field index $k = 7.251713$.}
\label{tab:2}
\begin{ruledtabular}
\begin{tabular}{lccccccc}
Topology and Excitation Mode & $L_S / S_S$ (m) & $(Q_x, Q_z)_{300}$ & $\Delta Q_{\max}$ & $\Delta r_{\mathrm{total}}$ (m) & $B_{\mathrm{peak}}$ (T) & $\beta_{z,\max}$ (m) & Feasible \\
\colrule
mirror-FD (8-indep., best) & $3.80 / 0.95$ & $(3.122, 2.726)$ & $3.7 \times 10^{-4}$ & 0.7614 & 1.5472 & 7.4381 & Yes \\
mirror-FD (8-indep.) & $4.00 / 0.95$ & $(3.156, 3.098)$ & 0.0 & 0.7841 & 1.5621 & 7.6177 & Yes \\
mirror-FD (4-family, M4-ref)$^{\dagger}$ & $4.00 / 0.85$ & $(3.156, 3.117)$ & $1.0 \times 10^{-6}$ & 0.7991 & 1.5818 & 7.9120 & Yes \\
FD-FD-FD-FD (8-indep., A8-ref) & $3.60 / 0.95$ & $(3.171, 2.843)$ & $1.1 \times 10^{-3}$ & 0.8790 & 1.6948 & 7.9403 & No \\
FD-DF-DF-FD (8-indep.) & $3.80 / 0.85$ & $(3.237, 2.839)$ & $5.8 \times 10^{-4}$ & 0.8895 & 1.8166 & 7.9750 & No \\
FD-DF-DF-FD (8-indep.) & $4.00 / 0.95$ & $(3.250, 2.742)$ & 0.0 & 1.0230 & 1.8561 & 7.9788 & No \\
FD-DF-FD-DF (8-indep.) & $4.00 / 0.95$ & $(3.334, 2.870)$ & 0.0 & 0.9418 & 1.8104 & 8.0417 & No \\
FD-DF-FD-DF (4-family) & $4.00 / 0.95$ & $(3.285, 2.329)$ & $2.0 \times 10^{-6}$ & 0.9113 & 1.6510 & 12.3156 & No \\
\end{tabular}
\end{ruledtabular}
\vspace{2pt}\raggedright\footnotesize
$^{\dagger}$~Note: On the $L_S/S_S = 4.00/0.85~\mathrm{m}$ skeleton, the minimum-$\beta_{z,\max}$ solution under strict 4-family symmetric excitation reaches $\Delta r_{\mathrm{total}} = 0.7973~\mathrm{m}$, $B_{\mathrm{peak}} = 1.5897~\mathrm{T}$, and $\beta_{z,\max} = 7.7326~\mathrm{m}$; M4-ref is the 4-family baseline adopted for the subsequent nonlinear analyses. In addition, the optimal 4-family solution on the $L_S/S_S = 4.00/0.95~\mathrm{m}$ skeleton yields $\Delta r_{\mathrm{total}} = 0.8001~\mathrm{m}$, exceeding the $0.80~\mathrm{m}$ limit by only $0.08~\mathrm{mm}$.
\end{table*}

\begin{figure*}[tb]
\centering
\includegraphics[width=\textwidth]{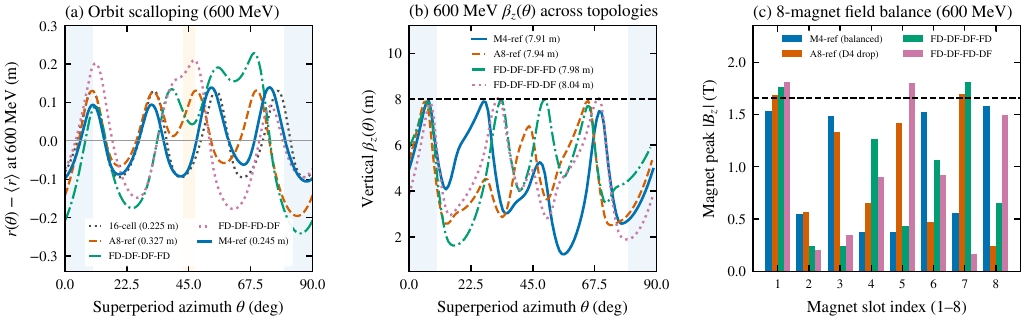}
\caption{Physical comparison of the four topologies at 600~MeV from 3D Fixfield tracking. (a) Centered closed-orbit scalloping $r(\theta) - \langle r \rangle$: the 16-cell baseline ($0.225~\mathrm{m}$) and M4-ref ($0.245~\mathrm{m}$) remain compact, whereas A8-ref ($0.327~\mathrm{m}$) and both inverted topologies exhibit severe scalloping or one-sided outward bulging; (b) azimuthal distribution of the 600~MeV vertical beta function $\beta_z(\theta)$ across one superperiod; (c) comparison of peak closed-orbit field $|B_z|$ across magnet slots 1--8.}
\label{fig:4}
\end{figure*}

Combining Table~\ref{tab:2} with the 600~MeV closed orbits and slot-by-slot peak fields in Fig.~\ref{fig:4} clarifies the physical mechanisms limiting each topology at high energy. For $L_S \le 4.0~\mathrm{m}$ and $\zeta = 52^\circ$, mirror-FD places focusing and defocusing pairs symmetrically across the long and short straight sections, maintaining balanced peak fields of $1.50\text{--}1.58~\mathrm{T}$ across all four focusing magnets. This compresses the 600~MeV orbit scalloping to $0.245~\mathrm{m}$, close to the $0.225~\mathrm{m}$ of the 16-cell uniform ring. Enabling 8-magnet independent excitation widens the optical margins further, reducing the parameters at $L_S = 3.80~\mathrm{m}$ to $\Delta r_{\mathrm{total}} = 0.7614~\mathrm{m}$, $B_{\mathrm{peak}} = 1.5472~\mathrm{T}$, and $\beta_{z,\max} = 7.4381~\mathrm{m}$. As $L_S$ is pushed to $4.20~\mathrm{m}$, however, compression of the medium straight sections and enhanced quadratic beta-function growth across the longer LS drift drive $\beta_{z,\max}$ and $\Delta r_{\mathrm{total}}$ back against the engineering limits [Fig.~\ref{fig:3}(h)].

The infeasibility of the other three topologies stems from azimuthal excitation imbalance and amplified orbit scalloping triggered by polarity reordering. In conventional asymmetric FD-FD-FD-FD, unlike-polarity interfaces across LS and SS destroy local reflection symmetry. To close the orbit and sustain vertical focusing, the peak closed-orbit field of the trailing defocusing magnet D4 (slot~8) collapses to $0.24~\mathrm{T}$ [Fig.~\ref{fig:4}(c)]. The resulting compensation pushes F1 and F4 above the $1.66~\mathrm{T}$ limit and enlarges the 600~MeV orbit scalloping to $0.327~\mathrm{m}$, forcing $\Delta r_{\mathrm{total}} \ge 0.879~\mathrm{m}$. Mixed-inverted FD-DF-DF-FD also has unlike-polarity pairs across LS and SS, while clustering adjacent defocusing magnets (D1--MS--D2) and adjacent focusing magnets (F3--MS--F4) at the two medium straight sections. This left--right asymmetry causes the 600~MeV closed orbit to bulge sharply outward in the second half of the superperiod [Fig.~\ref{fig:4}(a)], driving $\Delta r_{\mathrm{total}}$ to $0.89\text{--}1.02~\mathrm{m}$ and pushing the clustered focusing-magnet peak fields to $1.82\text{--}1.86~\mathrm{T}$. Finally, although alternating-inverted FD-DF-FD-DF possesses double mirror symmetry geometrically, placing focusing pairs across both LS and SS while shifting defocusing pairs to the medium straight sections weakens reverse-bend orbit shaping and focusing balance at SS. Under 4-family symmetry, the vertical beta function grows to $\beta_{z,\max} = 12.32~\mathrm{m}$. Even with 8-magnet independent excitation suppressing $\beta_{z,\max}$ to $8.04~\mathrm{m}$, both the total radial excursion ($0.9418~\mathrm{m}$) and peak magnetic field ($1.8104~\mathrm{T}$) remain far above the engineering limits.

\section{Feasibility Boundaries Under Free Field Index and Geometric Parameter Variations}\label{sec:free_k}

\subsection{Deterministic Inverse Tune Mapping with Free Field Index}\label{sec:free_k_inv}

Because the optimization in Sec.~\ref{sec:fixed_k} fixed the field index at the high-energy reference value $k = 7.251713$ and relied on stochastic evolutionary search, we must verify whether releasing $k$ and scanning the full tune space uncovers any missed feasible regions for the infeasible topologies or at $L_S = 4.20~\mathrm{m}$. To this end, we constructed a deterministic inverse tune map for all six configurations at baseline magnet angular widths, solving 34,704 skeleton--working-point combinations across a discrete grid spanning $L_S \in [3.4, 4.2]~\mathrm{m}$, $S_S \in [0.80, 1.05]~\mathrm{m}$, and $\zeta \in [45^\circ, 52^\circ]$. At each target working point $(Q_{x,300}, Q_{z,300})$, the solver exactly matched the target tunes in the relative-excitation subspace (6D for 8-magnet independent mode; 2D for 4-family symmetric mode) while jointly adjusting the global field index $k$ and overall field scale factor, subjecting all six configurations to identical search conditions and feasibility criteria.

\begin{figure*}[tb]
\centering
\includegraphics[width=\textwidth]{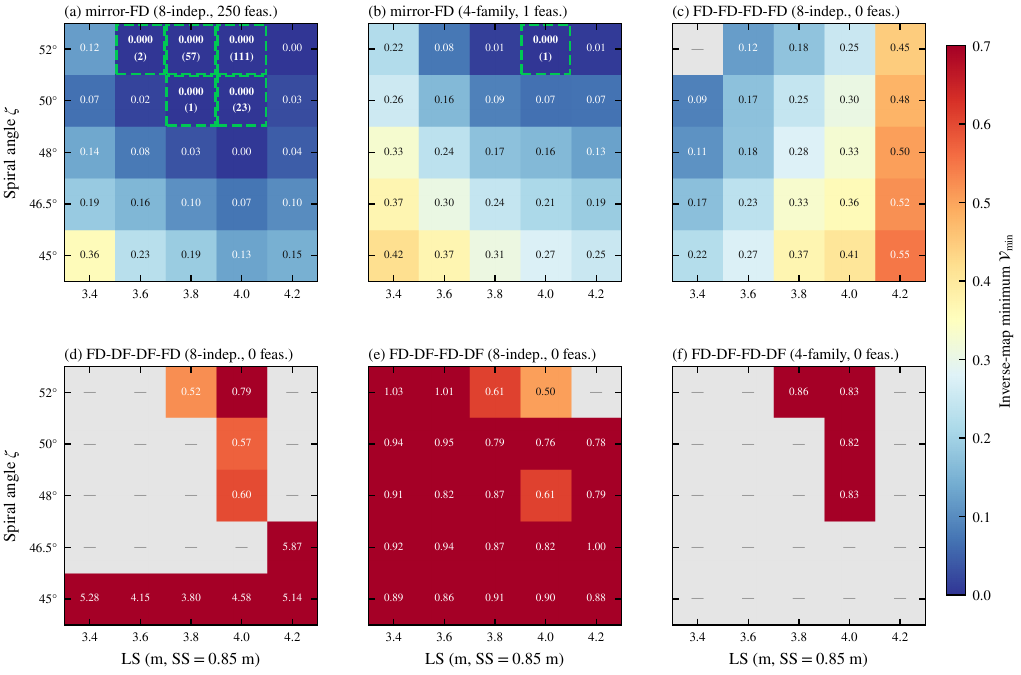}
\caption{Deterministic inverse tune-mapping results with free field index $k$ across the six configurations ($S_S = 0.85~\mathrm{m}$ slice). Tile values give the minimum normalized violation $V_{\min}$ for each geometric skeleton; green dashed frames and parenthetical integers indicate the number of feasible working points satisfying all engineering constraints (gray ``---'' denotes nonconvergence on the grid).}
\label{fig:5}
\end{figure*}

Figure~\ref{fig:5} shows the inverse-mapping results on the $S_S = 0.85~\mathrm{m}$ slice. Across all 34,704 grid evaluations, mirror-FD remains the sole topology with feasible solutions. Under 8-magnet independent excitation, it yields 250 feasible working points concentrated in $\zeta = 50^\circ\text{--}52^\circ$ and $L_S = 3.6\text{--}4.0~\mathrm{m}$ (with 2, 91, and 157 points at $L_S = 3.6, 3.8$, and $4.0~\mathrm{m}$, respectively). Strict 4-family symmetric excitation produces only 1 feasible working point, located at $\zeta = 52^\circ$, $L_S = 4.0~\mathrm{m}$, and $S_S = 0.85~\mathrm{m}$. By contrast, FD-FD-FD-FD ($V_{\min} = 0.0873$), FD-DF-DF-FD ($0.4931$), and both 8-magnet independent and 4-family symmetric FD-DF-FD-DF ($0.5033$ and $0.7567$, respectively) remain completely infeasible across the entire grid.

Critically, even with $k$ free to vary, extending $L_S$ to $4.20~\mathrm{m}$ at baseline magnet angular widths reduces the feasible working-point count of all six configurations to zero [Fig.~\ref{fig:6}(a)]. The closest 8-magnet independent mirror-FD case ($\zeta = 52^\circ$, $S_S = 0.85~\mathrm{m}$) attains $\Delta r_{\mathrm{total}} = 0.8013~\mathrm{m}$, $B_{\mathrm{peak}} = 1.615~\mathrm{T}$, and $\beta_{z,\max} = 8.0079~\mathrm{m}$ at its best working point $(3.20, 3.15)$ with $k = 7.368$. It thus simultaneously exceeds both the radial-excursion and vertical-beta limits by a narrow margin ($V_{\min} = 0.0026$). Meanwhile, 4-family symmetric mirror-FD fails because $\beta_{z,\max} = 8.0503~\mathrm{m}$ exceeds the upper bound. Fixed-$k$ evolutionary scans and free-$k$ inverse tune mapping thus consistently establish $L_S \le 4.0~\mathrm{m}$ as the engineering upper bound at baseline magnet angular widths.

\subsection{Magnet-Geometry Variations and Wide-Domain Joint Optimization Boundaries}\label{sec:free_k_wide}

\begin{figure*}[tb]
\centering
\includegraphics[width=\textwidth]{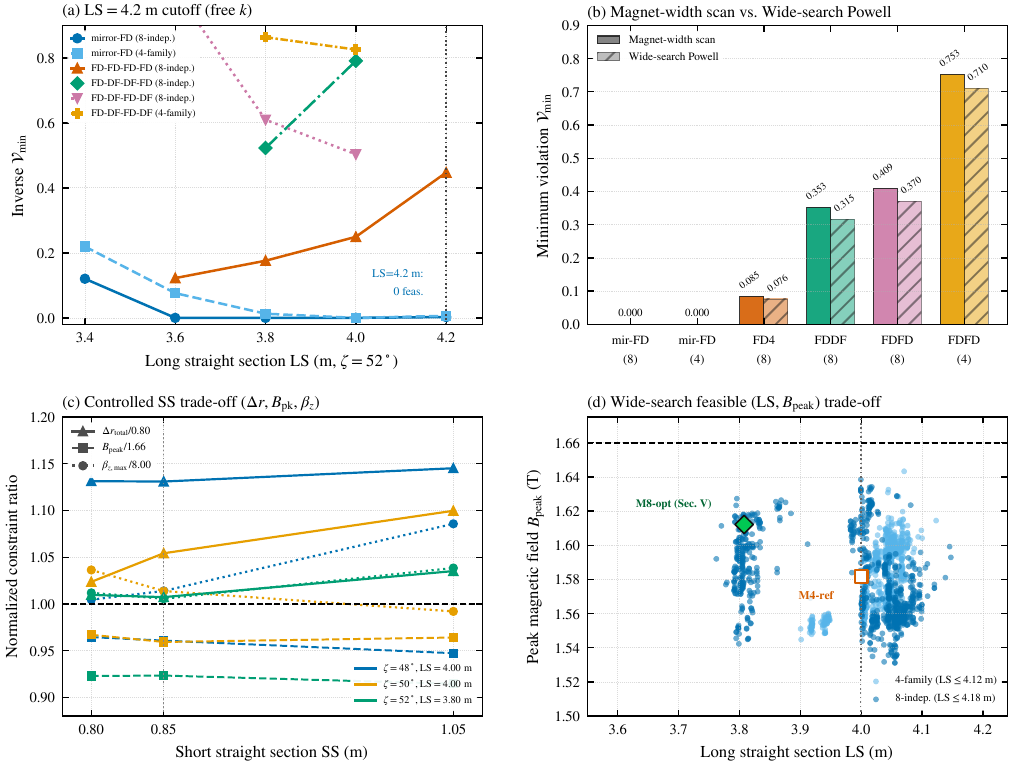}
\caption{Linear feasibility boundaries under free field index and wide-domain geometric variations. (a) Minimum violation $V_{\min}$ versus $L_S$ from free-$k$ inverse mapping on the baseline-width, $\zeta = 52^\circ$, $S_S = 0.85~\mathrm{m}$ slice, showing the cutoff at $L_S = 4.20~\mathrm{m}$; (b) comparison of minimum violations across the six configurations after magnet-width scans and wide-domain multi-start Powell refinement; (c) normalized engineering-metric trade-offs versus short straight section $S_S$ for near-feasible mirror-FD (4-family) skeletons (blue, orange, and green curves correspond to $\zeta = 48^\circ / L_S = 4.00~\mathrm{m}$, $\zeta = 50^\circ / L_S = 4.00~\mathrm{m}$, and $\zeta = 52^\circ / L_S = 3.80~\mathrm{m}$, respectively, for $S_S \in \{0.80, 0.85, 1.05\}~\mathrm{m}$); (d) distribution of feasible mirror-FD solutions in the $(L_S, B_{\mathrm{peak}})$ plane from wide-domain four-objective optimization, marking the maximum feasible long straight sections for 4-family and 8-magnet independent modes ($4.12~\mathrm{m}$ and $4.18~\mathrm{m}$) alongside the Sec.~\ref{sec:fixed_k} 4-family baseline M4-ref and the Sec.~\ref{sec:nonlinear} optimal-DA lattice M8-opt.}
\label{fig:6}
\end{figure*}

To test whether relaxing the magnet geometry and spiral angle alters this topological hierarchy or extends the $L_S$ limit, we conducted controlled geometric parameter scans followed by wide-domain four-objective joint optimizations. First, holding the 4-fold superperiod topology fixed, we systematically varied the effective magnet angular widths and intra-cell gap $(\theta_F, \theta_D, \theta_S)$ while performing a controlled sweep of the short straight section $S_S \in \{0.80, 0.85, 1.05\}~\mathrm{m}$ [Figs.~\ref{fig:6}(b) and \ref{fig:6}(c)]. Varying the magnet and gap widths alone fails to bring any non-mirror-FD topology into the feasible domain: the minimum violations remain at $0.085$, $0.353$, $0.409$, and $0.753$ for FD-FD-FD-FD, FD-DF-DF-FD, and 8-magnet independent and 4-family symmetric FD-DF-FD-DF, respectively. The short-straight-section trade-off curves [Fig.~\ref{fig:6}(c)] expose the physical origin of the tightening boundary. Shortening $S_S$ frees azimuthal space to reduce $\Delta r_{\mathrm{total}}$, but intensifies local fringe-field overlap and optical modulation across SS. This drives $B_{\mathrm{peak}}$ or $\beta_{z,\max}$ past the engineering limits, creating a tightly coupled trade-off among $L_S$, $\Delta r_{\mathrm{total}}$, and $\beta_{z,\max}$.

Next, we performed wide-domain four-objective evolutionary optimization across all six configurations, simultaneously minimizing $(\Delta r_{\mathrm{total}}, B_{\mathrm{peak}}, \beta_{z,\max}, -L_S)$ with no artificial resonance-avoidance penalty so as to objectively map the limits of linear and geometric feasibility. The search simultaneously released $L_S \in [3.5, 4.3]~\mathrm{m}$, $S_S \in [0.8, 1.2]~\mathrm{m}$, $\zeta \in [36^\circ, 58^\circ]$, $k \in [4.5, 13.0]$, magnet angular widths $(\theta_F, \theta_D)$, and individual magnet excitations (forming 10D and 14D parameter spaces for 4-family symmetric and 8-magnet independent modes, respectively). Each run used quasi-random initialization and two independent random seeds evolved until hypervolume growth fell below $0.5\%$. To rule out incomplete evolutionary convergence near constraint boundaries, the closest-to-feasible candidates of each configuration were then refined via multi-start derivative-free local optimization (Powell's conjugate-direction method~\cite{powell1964}) minimizing the single-objective normalized violation $V(\mathbf{x})$ (full convergence checks are given in Appendix~\ref{app:conv}).

The wide-domain optimization confirms the robustness of the polarity selection rule. Even under 14D continuous optimization and multi-start local refinement, all four non-mirror-FD configurations remain strictly infeasible. Their converged lower bounds on violation are $0.076$ (FD-FD-FD-FD), $0.315$ (FD-DF-DF-FD), and $0.370$ and $0.710$ for 8-magnet independent and 4-family symmetric FD-DF-FD-DF, respectively [Fig.~\ref{fig:6}(b)]. For mirror-FD, 8-magnet independent and 4-family symmetric modes yield 825 and 879 fully feasible Pareto-front solutions, respectively. By slightly widening the D magnet and narrowing the F magnet while increasing the spiral angle ($\zeta$ raised to $52.6^\circ\text{--}53.4^\circ$) to restore vertical focusing, the maximum feasible long straight section of mirror-FD surpasses the $4.00~\mathrm{m}$ baseline-width limit, reaching $4.12~\mathrm{m}$ (4-family symmetric) and $4.18~\mathrm{m}$ (8-magnet independent) [Fig.~\ref{fig:6}(d)]. At the extreme $L_S = 4.18~\mathrm{m}$ boundary solution ($\zeta = 52.81^\circ$), independent 3D Fixfield linear-optics verification yields $\Delta r_{\mathrm{total}} = 0.80005~\mathrm{m}$, lying directly on the $0.80~\mathrm{m}$ limit and confirming that approximately $4.18~\mathrm{m}$ represents the practical upper bound on the long straight section for mirror-FD within the present parameter domain and engineering constraints.

\section{Nonlinear Dynamic Aperture, Particle-Loss Mechanisms, and Error Tolerances}\label{sec:nonlinear}

\subsection{Representative Lattice Parameters and Ideal Dynamic Aperture Comparison}\label{sec:nonlinear_da}

Drawing from the wide-domain feasible Pareto front and near-feasible reference solutions obtained in Sec.~\ref{sec:free_k}, we selected representative lattices spanning all four topologies and distinct working-point regimes for 300~MeV ideal geometric DA evaluation in 3D Fixfield. Table~\ref{tab:3} lists the complete geometric parameters and magnet reference fields $B_{0,i}$ for the three core reference lattices: the strict 4-family symmetric baseline M4-ref, the 8-magnet independent optimal-DA lattice M8-opt, and the asymmetric near-feasible reference A8-ref.

\begin{table*}[tb]
\caption{Geometric parameters and magnet reference fields $B_{0,i}$ for the three representative 4-fold superperiod lattices ($r_0 = 12.0~\mathrm{m}$, $\theta_S = 2.3875^\circ$, $\lambda = 0.30~\mathrm{m}$).}
\label{tab:3}
{\small\setlength{\tabcolsep}{3pt}
\begin{ruledtabular}
\begin{tabular}{lccc}
Parameter / Magnet Slot & M4-ref (mirror 4-family) & M8-opt (mirror 8-indep. DA) & A8-ref (asymmetric ref.) \\
\colrule
Azimuthal polarity (slots 1--8) & \cell{F1--D1--F2--D2--\\D3--F3--D4--F4} & \cell{F1--D1--F2--D2--\\D3--F3--D4--F4} & \cell{F1--D1--F2--D2--\\F3--D3--F4--D4} \\
Spiral angle $\zeta$ (deg) / field index $k$ & $52.000 / 7.2517$ & $52.005 / 7.2445$ & $52.000 / 7.2517$ \\
Magnet angular width $\theta_F / \theta_D$ (deg) & $5.9083 / 2.9542$ & $5.8660 / 2.9967$ & $5.9083 / 2.9542$ \\
Straight sections $L_S / M_S / S_S$ (m) & $4.000 / 1.973 / 0.850$ & $3.808 / 2.067 / 0.855$ & $3.600 / 2.123 / 0.950$ \\
$B_{0,\mathrm{F1}} / B_{0,\mathrm{F4}}$ (T) & $-1.9644 / -1.9644$ & $-1.8991 / -1.7857$ & $-2.0528 / -2.0545$ \\
$B_{0,\mathrm{D1}} / B_{0,\mathrm{D4}}$ (T) & $+0.7951 / +0.7951$ & $+0.8541 / +0.6797$ & $+0.7654 / +0.3511$ \\
$B_{0,\mathrm{F2}} / B_{0,\mathrm{F3}}$ (T) & $-1.8935 / -1.8935$ & $-1.8015 / -1.7752$ & $-1.6178 / -1.7192$ \\
$B_{0,\mathrm{D2}} / B_{0,\mathrm{D3}}$ (T) & $+0.5384 / +0.5384$ & $+0.4629 / +0.5218$ & $+0.8588 / +0.6360$ \\
\end{tabular}
\end{ruledtabular}}
\end{table*}

Table~\ref{tab:3} illuminates the physical mechanism behind the performance gain when mirror-FD is relaxed to 8-magnet independent excitation. Relative to M4-ref, M8-opt retains magnet center azimuths strictly symmetric about the straight-section midpoints, shifting only $0.042^\circ$ of angular width from F to D magnets (while maintaining the exact $45.00^\circ$ total magnet-plus-gap closure). In field excitation, the mirror-symmetry departure of the high-field main focusing pairs is modest---only $1.5\%$ between the inner pair F2/F3 and $6.2\%$ between the outer pair F1/F4---whereas the primary asymmetric tuning occurs in the low-field defocusing magnets ($12.0\%$ for D2/D3 and $22.7\%$ for D1/D4). Because all eight magnets in the 4-fold superperiod share the same sign of a steep spiral angle ($\zeta \approx 52^\circ$), spiral-edge vertical focusing exhibits an intrinsic chiral (entrance-versus-exit) asymmetry; consequently, strict 4-family symmetric excitation produces an asymmetric $\beta_z(\theta)$ envelope between the first and second halves of the superperiod. Independent 8-magnet excitation effectively compensates this spiral-induced chiral optical asymmetry through independent adjustment of the low-field D magnets and minor trimming of the F magnets, simultaneously reducing $\beta_{z,\max}$ and closed-orbit scalloping. From an engineering standpoint, this implies that all four F magnets can retain a uniform yoke design equipped with low-power trim coils, while the main independent powering is assigned to the low-field D magnets. By contrast, A8-ref lacks mirror symmetry, causing its trailing D4 reference field to drop to $+0.3511~\mathrm{T}$ while forcing $|B_0|$ of F1 and F4 above $2.05~\mathrm{T}$.

\begin{figure*}[tb]
\centering
\includegraphics[width=\textwidth]{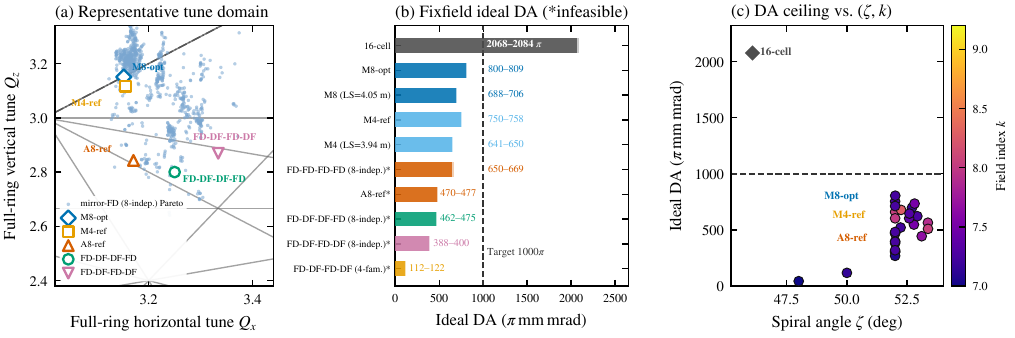}
\caption{Working-point distribution, ideal geometric dynamic aperture at 300~MeV, and $(\zeta, k)$ upper-envelope scaling of representative lattices. (a) Locations of representative lattices on the full-ring tune diagram (overlaid with fourth-order structural resonance lines); (b) comparison of ideal DA intervals across the 16-cell baseline and the four 4-fold topologies (asterisks $^{*}$ denote solutions violating hard linear-optics constraints; M8 and M4 abbreviate 8-magnet independent and 4-family symmetric mirror-FD lattices, respectively); (c) upper envelope of ideal DA as a function of $(\zeta, k)$ compared with the 16-cell baseline.}
\label{fig:7}
\end{figure*}

\begin{table*}[tb]
\caption{Ideal 300~MeV geometric dynamic aperture and 3D Fixfield linear-optics verification for the 16-cell baseline and representative lattices across the four 4-fold topologies.}
\label{tab:4}
{\small\setlength{\tabcolsep}{2.5pt}
\begin{ruledtabular}
\begin{tabular}{lccccccccc}
Topology and Lattice & $\zeta$ & $k$ & $L_S/S_S$ & $(Q_x, Q_z)_{300}$ & $\Delta r_{\mathrm{total}}$ & $B_{\mathrm{peak}}$ & $\beta_{z,\max}$ & Ideal DA & Loss plane \\
 & (deg) & & (m) & & (m) & (T) & (m) & ($\pi\,\mathrm{mm\cdot mrad}$) & (turn) \\
\colrule
16-cell baseline & 46.08 & 7.252 & $2.20 / 2.20$ & $(3.154, 2.455)$ & 0.7972 & 1.6385 & 6.6979 & $2068.1\text{--}2084.4$ & $+z$ (348) \\
mirror-FD (8-indep., M8-opt) & 52.01 & 7.244 & $3.81 / 0.85$ & $(3.152, 3.151)$ & 0.7770 & 1.6121 & 7.4578 & $800.0\text{--}809.4$ & $-z$ (96) \\
mirror-FD (8-indep., $L_S = 4.05~\mathrm{m}$) & 52.70 & 7.169 & $4.05 / 0.84$ & $(3.144, 3.210)$ & 0.7976 & 1.5298 & 7.8974 & $687.5\text{--}706.3$ & $+z$ (79) \\
mirror-FD (8-indep., $L_S = 4.06~\mathrm{m}$) & 53.36 & 7.910 & $4.06 / 0.84$ & $(3.301, 3.168)$ & 0.7614 & 1.5625 & 7.7959 & $558.6\text{--}569.3$ & $-z$ (125) \\
mirror-FD (4-family, M4-ref) & 52.00 & 7.252 & $4.00 / 0.85$ & $(3.156, 3.117)$ & 0.7991 & 1.5818 & 7.9120 & $750.0\text{--}757.8$ & $-z$ (73) \\
mirror-FD (4-family, $L_S = 3.94~\mathrm{m}$) & 52.60 & 7.315 & $3.94 / 0.91$ & $(3.166, 3.130)$ & 0.7981 & 1.5512 & 7.9334 & $640.6\text{--}650.0$ & $-z$ (458) \\
FD-FD-FD-FD (8-indep., free $k$)$^{*}$ & 52.00 & 8.045 & $3.60 / 0.85$ & $(3.350, 2.600)$ & 0.8376 & 1.6932 & 8.4203 & $650.0\text{--}668.8$ & $+z$ (185) \\
FD-FD-FD-FD (8-indep., A8-ref)$^{*}$ & 52.00 & 7.252 & $3.60 / 0.95$ & $(3.171, 2.843)$ & 0.8790 & 1.6948 & 7.9403 & $469.7\text{--}477.3$ & $-z$ (478) \\
FD-DF-DF-FD (8-indep.)$^{*}$ & 52.00 & 7.280 & $3.80 / 0.80$ & $(3.250, 2.800)$ & 1.0681 & 1.8568 & 8.0140 & $462.5\text{--}475.0$ & $+z$ (438) \\
FD-DF-FD-DF (8-indep.)$^{*}$ & 52.00 & 7.252 & $4.00 / 0.95$ & $(3.334, 2.870)$ & 0.9418 & 1.8104 & 8.0417 & $387.5\text{--}400.0$ & $-z$ (27) \\
FD-DF-FD-DF (4-family)$^{*}$ & 50.00 & 7.154 & $4.00 / 1.05$ & $(3.250, 2.400)$ & 0.9557 & 1.5839 & 12.4233 & $112.5\text{--}121.9$ & $-z$ (953) \\
\end{tabular}
\end{ruledtabular}}
\vspace{2pt}\raggedright\footnotesize
$^{*}$~Solutions marked with an asterisk violate hard linear-optics engineering constraints and serve only as nonlinear-dynamics references. Separate verification of the $L_S = 4.18~\mathrm{m}$ boundary solution ($\zeta = 52.81^\circ$) gives an ideal DA of $725.0\text{--}743.8~\pi\,\mathrm{mm\cdot mrad}$, but 3D linear-optics verification yields $\Delta r_{\mathrm{total}} = 0.80005~\mathrm{m}$, marginally exceeding the $0.80~\mathrm{m}$ limit.
\end{table*}

Figure~\ref{fig:7} and Table~\ref{tab:4} establish the nonlinear-aperture hierarchy across the four 4-fold topologies. Ideal geometric DAs of all feasible lattices fall within $558.6\text{--}809.4~\pi\,\mathrm{mm\cdot mrad}$, with no feasible solution exceeding $1000~\pi\,\mathrm{mm\cdot mrad}$. Among the sampled lattices, M8-opt achieves the highest ideal DA ($800.0\text{--}809.4~\pi\,\mathrm{mm\cdot mrad}$, midpoint $804.7~\pi\,\mathrm{mm\cdot mrad}$). This represents an increase of approximately $6.7\%$ over the strict 4-family symmetric baseline M4-ref ($750.0\text{--}757.8~\pi\,\mathrm{mm\cdot mrad}$) while preserving ample linear-optics margins ($\Delta r_{\mathrm{total}} = 0.777~\mathrm{m}$, $B_{\mathrm{peak}} = 1.612~\mathrm{T}$, $\beta_{z,\max} = 7.458~\mathrm{m}$). Feasible high-spiral-angle solutions with $L_S \ge 4.05~\mathrm{m}$ ($\zeta = 52.7^\circ\text{--}53.4^\circ$) still maintain ideal DAs of $558.6\text{--}706.3~\pi\,\mathrm{mm\cdot mrad}$. Even when linear-optics constraints are disregarded, both inverted topologies exhibit markedly inferior ideal DAs: only $462.5\text{--}475.0~\pi\,\mathrm{mm\cdot mrad}$ for FD-DF-DF-FD, and $387.5\text{--}400.0$ and $112.5\text{--}121.9~\pi\,\mathrm{mm\cdot mrad}$ for 8-magnet independent and 4-family symmetric FD-DF-FD-DF, respectively. Accordingly, the 3D engineering error-tolerance evaluation below focuses on the 16-cell baseline, M8-opt, M4-ref, and A8-ref.

\subsection{Vertical Acceptance, Tune Shift with Amplitude, and Resonance-Driven Loss Mechanisms}\label{sec:nonlinear_loss}

\begin{figure*}[tb]
\centering
\includegraphics[width=\textwidth]{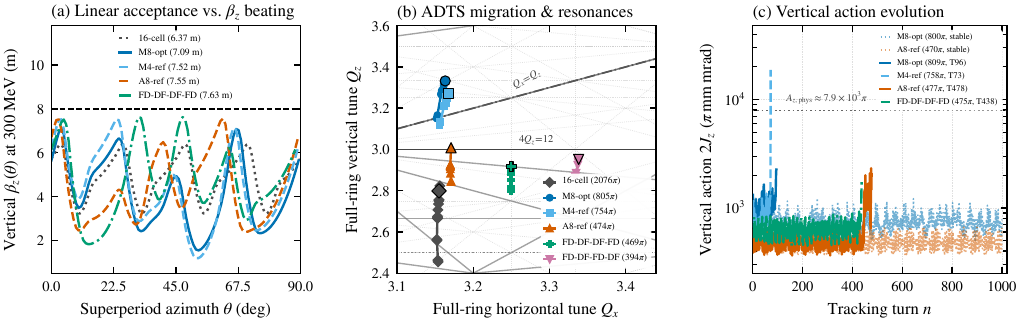}
\caption{Mechanisms limiting dynamic aperture in 4-fold superperiod lattices from turn-by-turn Fixfield tracking at 300~MeV. (a) Comparison of the vertical beta function $\beta_z(\theta)$ across one $90^\circ$ superperiod for the 16-cell baseline ($6.37~\mathrm{m}$), M8-opt ($7.09~\mathrm{m}$), M4-ref ($7.52~\mathrm{m}$), A8-ref ($7.55~\mathrm{m}$), and FD-DF-DF-FD ($7.63~\mathrm{m}$); (b) amplitude-dependent tune-shift trajectories extracted via frequency analysis of the complex Courant--Snyder phasor (overlaid with fourth-order structural and general resonance lines); (c) evolution of the vertical action $2J_z(n)$ versus turn number $n$ near the stability threshold and inside the stable region for representative lattices.}
\label{fig:8}
\end{figure*}

All particle losses across the representative lattices in Table~\ref{tab:4} occur at the vertical numerical cutoff boundary ($|z| = 0.25~\mathrm{m}$). Estimated purely from the single-plane linear vertical acceptance $A_{z,\mathrm{lin}} = z_{\max}^2 / \beta_{z,\max}$, the linear acceptances of M8-opt ($7.09~\mathrm{m}$), M4-ref ($7.52~\mathrm{m}$), A8-ref ($7.55~\mathrm{m}$), and FD-DF-DF-FD ($7.63~\mathrm{m}$) at 300~MeV are reduced by only $10\%\text{--}17\%$ relative to the 16-cell baseline ($6.37~\mathrm{m}$) [Fig.~\ref{fig:8}(a)]. This is far too small to account for the $2.6\text{--}4.4$-fold drop in DA. Amplitude-dependent tune trajectories extracted via frequency analysis of the complex Courant--Snyder phasor~\cite{laskar1992} reveal the true mechanism [Figs.~\ref{fig:8}(b) and \ref{fig:8}(c)]. Lowering the superperiodicity from 16 to 4 introduces fourth-order systematic structural resonances (such as $4Q_z = 12$). These couple with strong high-order nonlinearities from the steep spiral-edge fringe fields ($\zeta \ge 52^\circ$) to drive pronounced amplitude-dependent tune shift (ADTS) and rapid action growth. Just above the stability threshold, M4-ref (turn~73), M8-opt (turn~96), FD-DF-DF-FD (turn~438), and A8-ref (turn~478) all exhibit a steep blow-up of the vertical action $2J_z$. They rapidly cross the collimation acceptance $A_{z,\mathrm{phys}} \approx 7.9 \times 10^3~\pi\,\mathrm{mm\cdot mrad}$ and lose particles on the vertical boundary. Conversely, particles launched just below threshold (e.g., M8-opt at $800~\pi\,\mathrm{mm\cdot mrad}$ and A8-ref at $470~\pi\,\mathrm{mm\cdot mrad}$) execute bounded oscillations throughout the full tracking duration [Fig.~\ref{fig:8}(c)]. By contrast, the high 16-fold symmetry of the uniform ring suppresses all non-$16p$ systematic structural resonances and operates at a gentler spiral angle ($46.08^\circ$), sustaining a broad stability region exceeding $2060~\pi\,\mathrm{mm\cdot mrad}$.

\subsection{Engineering Error Sensitivity and 3D Dynamic Aperture Tolerances}\label{sec:nonlinear_err}

\begin{figure*}[tb]
\centering
\includegraphics[width=\textwidth]{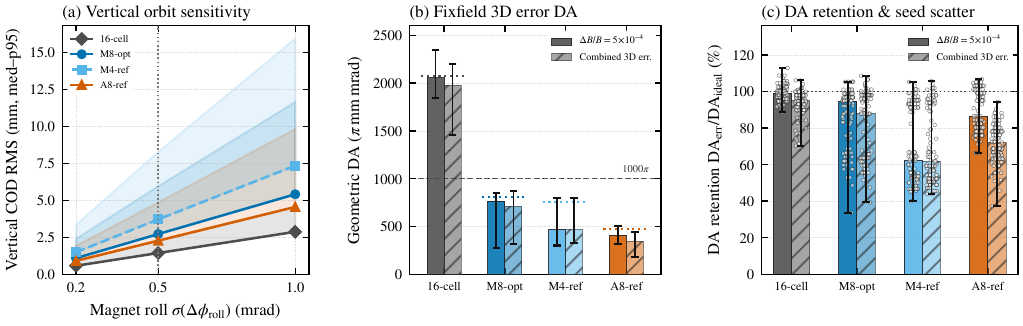}
\caption{Comparison of engineering error sensitivity and 3D dynamic-aperture retention at 300~MeV for the 16-cell baseline, M8-opt, M4-ref, and A8-ref. (a) Median and 95th-percentile band of vertical rms closed-orbit distortion under linear magnet roll errors; (b) median and full range of geometric DA from 3D Fixfield error tracking; (c) normalized DA retention and individual-seed distributions.}
\label{fig:9}
\end{figure*}

Building on the linear-optics and ideal-DA screening above, we conducted a unified engineering error-tolerance study for the 16-cell baseline, M8-opt, M4-ref, and A8-ref using truncated Gaussian error distributions with shared random seeds. The assessment comprises both linear and nonlinear analyses. In the linear analysis, 100 random seeds were evaluated via second-order 4D coupled transfer matrices by applying independent relative field errors $\sigma(\Delta B/B)$, radial misalignments $\sigma_r$, vertical misalignments $\sigma_z$, and roll errors $\sigma_{\mathrm{roll}}$ to each of the 32 magnets in the ring. We quantified closed-orbit distortion (COD), $\beta_z$ beating, linear coupling strength $|C^{-}|$, and transverse mode leakage. In the nonlinear analysis, 100 random seeds were tracked at sixth order in 3D Fixfield to determine geometric DA retention under field-strength errors alone ($\sigma(\Delta B/B) = 5 \times 10^{-4}$) and under combined 3D errors (superimposing $\sigma_z = 0.2~\mathrm{mm}$ and $\sigma_{\mathrm{roll}} = 0.5~\mathrm{mrad}$ on top of the independent magnet field errors). To avoid internal fringe-field truncation while maintaining alignment granularity identical to the 16-cell uniform ring, we retain Fixfield's single continuous $90^\circ$ superperiod element. Computation is accelerated by a sixth-order 1D spiral-phase field map together with an analytical per-pole alignment extension. Over the first 50 turns, this field map matches the analytical model within $1 \times 10^{-8}~\mathrm{m}$ in spatial coordinates (typically $0\text{--}2 \times 10^{-11}~\mathrm{m}$). The 32 magnets are grouped into 16 F--D doublets, with independent vertical offsets and roll rotations applied about each doublet center (while field errors remain independent across all 32 magnets). This 16-doublet alignment model preserves realistic fringe-field overlap alongside incoherent inter-doublet alignment perturbations; the nonlinear error results should therefore be interpreted jointly with the 32-magnet independent linear scans.

\begin{table*}[tb]
\caption{Summary of 300~MeV engineering error tolerances for the four representative lattices: linear closed-orbit distortion, $\beta_z$ beating, and transverse coupling (median / 95th percentile), together with median, full range, and retention of geometric DA from 3D Fixfield error tracking.}
\label{tab:5}
{\small\setlength{\tabcolsep}{3pt}
\begin{ruledtabular}
\begin{tabular}{lcccc}
Error Tolerance and Nonlinear Metric & \cell{16-cell\\baseline} & \cell{M8-opt\\(mirror 8-indep.)} & \cell{M4-ref\\(mirror 4-family)} & \cell{A8-ref\\(asymmetric)} \\
\colrule
\cell[l]{Horizontal rms COD at\\$\sigma(\Delta B/B)=5\times 10^{-4}$ (mm)} & $2.68 / 5.36$ & $2.51 / 5.35$ & $2.46 / 5.37$ & $2.14 / 4.78$ \\
Vertical rms COD at $\sigma_z=0.2~\mathrm{mm}$ (mm) & $0.23 / 0.34$ & $0.65 / 1.34$ & $0.94 / 1.84$ & $0.56 / 1.25$ \\
Vertical rms COD at $\sigma_{\mathrm{roll}}=0.5~\mathrm{mrad}$ (mm) & $1.43 / 2.28$ & $2.72 / 5.95$ & $3.71 / 8.27$ & $2.27 / 4.85$ \\
\cell[l]{Max vertical beating $\Delta\beta_z/\beta_z$ at\\$\sigma_{\mathrm{roll}}=0.5~\mathrm{mrad}$ (\%)} & $0.06 / 0.15$ & $26.86 / 49.40$ & $0.55 / 2.75$ & $0.64 / 2.00$ \\
\cell[l]{Linear coupling $|C^{-}|$ / mode leakage\\at $\sigma_{\mathrm{roll}}=0.5~\mathrm{mrad}$} & $0.0022 / 0.00\%$ & $0.0014 / 27.84\%$ & $0.0017 / 0.09\%$ & --- $/ 0.51\%$ \\
\cell[l]{Error DA at $\sigma(\Delta B/B)=5\times 10^{-4}$,\\median (range, $\pi$)} & \cell{$2056.8$\\$(1840.8\text{--}2341.8)$} & \cell{$761.6$\\$(270.9\text{--}847.7)$} & \cell{$468.7$\\$(301.1\text{--}793.1)$} & \cell{$409.2$\\$(313.7\text{--}505.1)$} \\
DA retention at $\sigma(\Delta B/B)=5\times 10^{-4}$ (\%) & 99.1 & 94.6 & 62.2 & 86.4 \\
\cell[l]{Combined 3D error DA,\\median (range, $\pi$)} & \cell{$1976.4$\\$(1460.6\text{--}2201.8)$} & \cell{$708.1$\\$(316.4\text{--}874.2)$} & \cell{$465.6$\\$(330.4\text{--}798.0)$} & \cell{$342.3$\\$(177.1\text{--}446.8)$} \\
Combined 3D error DA retention (\%) & 95.2 & 88.0 & 61.8 & 72.3 \\
\end{tabular}
\end{ruledtabular}}
\vspace{2pt}\raggedright\footnotesize
Note: Two-sided stability boundaries were resolved for all seeds across all four lattices. Under combined 3D errors, the interquartile ranges (IQRs) of geometric DA are $511.9\text{--}788.6~\pi\,\mathrm{mm\cdot mrad}$ (retention $63.6\%\text{--}98.0\%$) for M8-opt, $393.8\text{--}702.7~\pi\,\mathrm{mm\cdot mrad}$ (retention $52.2\%\text{--}93.2\%$) for M4-ref, and $303.3\text{--}369.8~\pi\,\mathrm{mm\cdot mrad}$ (retention $64.1\%\text{--}78.1\%$) for A8-ref. Because the working point of A8-ref $(3.171, 2.843)$ lies far from the difference resonance $Q_x = Q_z$ and close to the sum resonance $Q_x + Q_z = 6$, its difference-coupling coefficient $|C^{-}|$ is marked ``---''.
\end{table*}

Linear error-scan results are summarized in Table~\ref{tab:5} and Fig.~\ref{fig:9}(a). Under pure midplane field errors $\sigma(\Delta B/B) = 5 \times 10^{-4}$, all four lattices exhibit comparable horizontal rms CODs (medians of $2.14\text{--}2.68~\mathrm{mm}$ at 300~MeV). At 600~MeV (e.g., $2.82/5.63$, $2.58/5.64$, and $2.25/5.02~\mathrm{mm}$ for the 16-cell baseline, M4-ref, and A8-ref, respectively), horizontal COD strictly obeys the radial scaling factor $r_{600}/r_{300} = (B\rho_{600}/B\rho_{300})^{1/(k+1)} \approx 1.051$. Pure radial misalignments $\sigma_r$ preserve midplane symmetry, yielding zero vertical COD and zero transverse coupling. At $\sigma_r = 0.2~\mathrm{mm}$, horizontal rms CODs remain submillimeter across all lattices (at most $0.77/1.60~\mathrm{mm}$ for M8-opt, with $\beta_z$ beating below $1.8\%$) and remain invariant between 300 and 600~MeV by scaling symmetry. Under midplane-symmetry-breaking vertical offsets ($\sigma_z = 0.2~\mathrm{mm}$) and roll errors ($\sigma_{\mathrm{roll}} = 0.5~\mathrm{mrad}$), however, the two mirror-FD lattices display starkly different sensitivities. Because the vertical tune of M4-ref ($Q_z = 3.117$) sits closer to the integer stopband $Q_z = 3$ with a larger vertical beta function, its median vertical rms COD reaches $0.94~\mathrm{mm}$ and $3.71~\mathrm{mm}$, exceeding the $0.65~\mathrm{mm}$ and $2.72~\mathrm{mm}$ of M8-opt. Conversely, maximizing ideal DA pushes the 300~MeV working point of M8-opt immediately adjacent to the linear difference coupling resonance $Q_x = Q_z$ [at $(3.1521, 3.1508)$, corresponding to a tune split of only $0.00135$]. Once $\sigma_{\mathrm{roll}} = 0.5~\mathrm{mrad}$ roll errors excite skew-quadrupole components, M8-opt suffers $26.86\%$ median (95th percentile $49.40\%$) vertical $\beta_z$ beating and $27.84\%$ transverse mode leakage. By comparison, M4-ref limits these values to medians of $0.55\%$ (95th percentile $2.75\%$) and $0.09\%$, respectively.

The 3D nonlinear error-tracking results directly reflect how these linear mechanisms govern dynamic aperture [Table~\ref{tab:5} and Figs.~\ref{fig:9}(b) and \ref{fig:9}(c)]. Under field-strength errors alone ($\sigma(\Delta B/B) = 5 \times 10^{-4}$), M8-opt and A8-ref maintain median DA retentions of $94.6\%$ and $86.4\%$ ($761.6$ and $409.2~\pi\,\mathrm{mm\cdot mrad}$, respectively), both outperforming M4-ref ($468.7~\pi\,\mathrm{mm\cdot mrad}$, $62.2\%$). Adding vertical offsets and roll errors widens this separation: the median DA of asymmetric A8-ref falls to $342.3~\pi\,\mathrm{mm\cdot mrad}$ ($72.3\%$ retention, worst seed $177.1~\pi\,\mathrm{mm\cdot mrad}$). For M4-ref, proximity of the vertical tune to the integer stopband $Q_z = 3$ ($2Q_z = 6$) and the fourth-order structural resonance $4Q_z = 12$ already degrades its stability domain substantially under symmetry-breaking field-gradient errors during long-term tracking. Adding alignment errors therefore lowers its median DA only slightly further to $465.6~\pi\,\mathrm{mm\cdot mrad}$ ($61.8\%$ retention). For M8-opt, superimposing vertical offsets and roll errors reduces the median DA from $761.6$ to $708.1~\pi\,\mathrm{mm\cdot mrad}$ ($88.0\%$ retention). While lower than the $95.2\%$ of the 16-cell baseline, this remains well above M4-ref and A8-ref; however, unfavorable seeds where skew-quadrupole coupling overlaps resonances can drop as low as $316.4~\pi\,\mathrm{mm\cdot mrad}$.

Taken together, the linear and nonlinear error-tolerance studies reveal a clear working-point design trade-off for high-energy 4-fold mirror-FD lattices. Placing the vertical tune too low (near $Q_z = 3$) amplifies vertical COD under roll errors and severely degrades DA retention under both field and 3D errors due to integer and fourth-order structural resonances. Conversely, operating too close to the $Q_x = Q_z$ coupling line dramatically amplifies linear $\beta_z$ beating and transverse coupling. During engineering finalization, one should leverage the flexibility of 8-magnet independent trimming to keep adequate separation from $Q_z = 3$ while steering the working point modestly away from the $Q_x = Q_z$ line. Alternatively, tightening the magnet roll alignment tolerance to $\sigma_{\mathrm{roll}} \le 0.2~\mathrm{mrad}$ reduces M8-opt's linear mode leakage to $5.06\%$ and $\beta_z$ beating to $4.45\%$, securing both a large dynamic aperture and stable linear optics.

\section{Conclusions}\label{sec:conclusions}

We have systematically investigated the linear feasibility boundaries and nonlinear beam dynamics of four magnet-polarity topologies under 4-family symmetric and 8-magnet independent excitation for a 300--600~MeV compact normal-conducting 4-fold scaling FFA. Multi-objective linear optics optimization and deterministic inverse tune mapping demonstrate that conventional asymmetric FD-FD-FD-FD and both inverted topologies (FD-DF-DF-FD and FD-DF-FD-DF) admit no feasible solutions under the high-energy engineering constraints owing to azimuthal excitation imbalance. Only the mirror-symmetric mirror-FD topology yields a feasible region near $\zeta \approx 52^\circ$, with a maximum long straight section of $L_S \le 4.0~\mathrm{m}$ at baseline magnet angular widths and up to $4.18~\mathrm{m}$ when magnet widths and spiral angle are varied. Releasing excitation to 8-magnet independent trimming within the mirror-FD skeleton compensates the chiral optical asymmetry of the unidirectional large spiral angle, substantially broadens the feasible domain, and raises the ideal 300~MeV geometric DA from $750\text{--}758$ (M4-ref) to $800\text{--}809~\pi\,\mathrm{mm\cdot mrad}$ (M8-opt), though still below that of the 16-cell uniform ring due to fourth-order structural resonances. Under combined 3D field and alignment errors, M8-opt maintains a median DA of $708.1~\pi\,\mathrm{mm\cdot mrad}$ ($88.0\%$ retention), significantly surpassing M4-ref ($61.8\%$) and A8-ref ($72.3\%$), but exhibits pronounced linear beta-beating and transverse coupling under roll errors because its working point lies immediately adjacent to $Q_x = Q_z$. Consequently, engineering finalization favors the mirror-FD topology with modest 8-magnet independent trimming, choosing a working point clear of both $Q_z = 3$ and $Q_x = Q_z$ (or enforcing $\sigma_{\mathrm{roll}} \le 0.2~\mathrm{mrad}$) to balance dynamic aperture with linear-envelope stability. Future work may relax the symmetric drift-skeleton constraint, allow independent variation of all four inter-cell drifts, and survey all 16 polarity permutations to assess the full aperture and straight-section potential of general 4-fold scaling FFAs.

\begin{acknowledgments}
The authors thank the CSNS Accelerator Physics Group for valuable discussions and support. This work was supported by the National Natural Science Foundation of China (Grant No.~12205317) and the Chinese Academy of Sciences.
\end{acknowledgments}

\appendix

\section{Benchmark Validation and Optimization Convergence Checks}\label{app:validation}

\subsection{Validation and Numerical Convergence Against the 3--12~MeV FETS-FFA Benchmark}\label{app:fets}

To validate both our explicit RK4 linear-optics solver and the continuous-superperiod 3D Fixfield model under unified coordinate and fringe-field conventions, we reproduced the 3--12~MeV FETS-FFA design~\cite{fetsffa2025} ($k = 7.4561$, $\zeta = 30^\circ$, $\lambda = 0.145492~\mathrm{m}$); quantitative comparisons are summarized in Table~\ref{tab:6}. Tightening the Fixfield integration step from $50~\mathrm{mm}$ to $25~\mathrm{mm}$ bounds the tune shift and extremal-radius shift within $|\Delta Q| \le 5.4 \times 10^{-5}$ and $|\Delta r| \le 0.062~\mathrm{mm}$, confirming convergence at the $25~\mathrm{mm}$ step size; for the 300--600~MeV high-energy lattices at a $5~\mathrm{mm}$ step size, RK4 and Fixfield agree to within $|\Delta Q| \le 3.6 \times 10^{-6}$ [Fig.~\ref{fig:2}(c)]. At 12~MeV and the working point $(3.26, 3.26)$, the closed-orbit radial maxima of all four doublets agree with Table~2.13 of Ref.~\cite{fetsffa2025} to within $0.051~\mathrm{mm}$. The 3~MeV geometric DA is $835.9\text{--}843.8~\pi\,\mathrm{mm\cdot mrad}$ (corresponding to a normalized DA of $66.9\text{--}67.5~\pi\,\mathrm{mm\cdot mrad}$ at $\beta\gamma = 0.080031$). This is approximately 1.31 times the value reported in Ref.~\cite{fetsffa2025} owing to the wider vertical numerical cutoff ($|z| \le 0.25~\mathrm{m}$) adopted here.

Across all 16 working points tabulated in Ref.~\cite{fetsffa2025}, the root-mean-square (rms) tune residuals between explicit RK4 and the reported values are $|\Delta Q_x| = 0.0117$ and $|\Delta Q_z| = 0.00028$ (with $|\Delta Q_z| \le 0.00058$ at all 16 points). Horizontally, 14 of the 16 points satisfy $|\Delta Q_x| \le 0.0079$, with the only larger deviations occurring at two boundary points: a maximum of $0.0360$ at $(3.76, 3.06)$ and $0.0248$ at $(3.06, 3.76)$. Our field reconstruction uses the 6-significant-digit reference fields from Tables~2.5--2.8 of Ref.~\cite{fetsffa2025} together with a single symmetric double-sided Enge soft-edge model. Near $(3.76, 3.06)$, the working point approaches the 4-fold horizontal integer stopband $Q_x = 4$ (sector phase advance $\mu_x = \pi Q_x / 2 = 338.4^\circ$, $|\sin\mu_x| \approx 0.368$). Small field-approximation discrepancies are therefore amplified by the sensitivity factor $\propto 1/|\sin\mu_x|$. At $(3.06, 3.76)$, although $|\sin\mu_x| \approx 0.996$ lies well away from the horizontal stopband, the vertical tune $Q_z = 3.76$ closely approaches the 4-fold vertical integer stopband $Q_z = 4$. Strong fringe-field modulation and high reverse-bend excitation amplify the field-reconstruction approximation there, introducing a horizontal tune residual of approximately $0.025$.

\begin{table*}[t]
\caption{Quantitative validation of explicit RK4 and 3D Fixfield (25~mm path step) against the 3--12~MeV FETS-FFA benchmark~\cite{fetsffa2025}.}
\label{tab:6}
\begin{ruledtabular}
\begin{tabular}{lcc}
Validation Quantity & Ref.~\cite{fetsffa2025} Reported & This Work (RK4 / Fixfield) \\
\colrule
Nominal tunes at 3 and 12~MeV $(Q_x, Q_z)$ & $(3.41, 3.39)$ & $(3.4114, 3.3898) / (3.4114, 3.3898)$ \\
Closed-orbit radial envelope at 3 and 12~MeV (m) & --- & $[3.5937, 3.8704]$ and $[3.9018, 4.2023]$ \\
12~MeV max vertical beta $\beta_{z,\max}$ (m) & --- & 1.9565 \\
$(3.26, 3.26)$ doublet 1--4 max radii $r_{\max}$ (m) & \cell{$4.1433, 4.2526,$\\$4.2291, 4.1831$} & \cell{$4.14330, 4.25263, 4.22914, 4.18305$\\($\mathrm{residual} \le 0.051~\mathrm{mm}$)} \\
16-point tune residuals (max / rms) & --- & \cell{$|\Delta Q_x|: 0.0360 / 0.0117;$\\$|\Delta Q_z|: 0.00058 / 0.00028$ (RK4)} \\
RK4 vs.\ Fixfield tune agreement (3, 12~MeV) & --- & $|\Delta Q| \le 3.55 \times 10^{-6}$ \\
Fixfield step convergence ($50 \to 25~\mathrm{mm}$) & --- & $|\Delta Q| \le 5.4 \times 10^{-5}$, $|\Delta r| \le 0.062~\mathrm{mm}$ \\
3~MeV geometric / normalized DA ($\pi\,\mathrm{mm\cdot mrad}$) & $637 / 51$ & $835.9\text{--}843.8 / 66.9\text{--}67.5$ \\
\end{tabular}
\end{ruledtabular}
\end{table*}

\subsection{Expanded Excitation Search-Box Verification and Optimization Convergence Checks}\label{app:conv}

Fixed-field-index optimizations employed a consistent evolutionary algorithm coupled with multi-start local refinement. Controlled scans of the short straight section $S_S$ [Fig.~\ref{fig:6}(c)] confirm that shortening $S_S$ alone reduces radial excursion only at the expense of elevating $B_{\mathrm{peak}}$ or $\beta_{z,\max}$. Furthermore, to verify that the compact field-strength search box ($|B_0| \in [0.8, 2.2]~\mathrm{T}$) did not artificially exclude feasible solutions for non-mirror-FD topologies, we widened the excitation bounds under identical random seeds. We then compiled the converged minimum violations and convergence deviations of all six configurations after wide-domain multi-start Powell local refinement (Table~\ref{tab:7}).

Consistent with the orthogonal angular-width scans, Table~\ref{tab:7} shows that expanding the excitation search box only slightly enlarges the local feasible boundary of mirror-FD (increasing the feasible skeleton count of 8-magnet independent mode from 23/35 to 24/35). By contrast, FD-FD-FD-FD, FD-DF-DF-FD, and FD-DF-FD-DF still produce zero linearly feasible solutions under both the expanded search box and 14D continuous wide-domain optimization---ruling out missed solutions due to overly restrictive search bounds.

\begin{table*}[t]
\caption{Expanded excitation-box checks at $\zeta = 52^\circ$ (fixed $k$) and converged minimum violations from wide-domain multi-start Powell refinement across all parameters.}
\label{tab:7}
{\small\setlength{\tabcolsep}{2.8pt}
\begin{ruledtabular}
\begin{tabular}{lccccccc}
\cell[l]{Topology and\\Excitation Mode} & Test Mode & \cell{$L_S / S_S$\\(m)} & \cell{Feasibility /\\Conv. Deviation} & \cell{$B_{\mathrm{peak}}$\\(T)} & $V_{\min}$ & \cell{$\Delta r_{\mathrm{total}}$\\(m)} & \cell{$\beta_{z,\max}$\\(m)} \\
\colrule
mirror-FD (4-family) & Fixed-$k$ expanded box & $3.80 / 0.95$ & $0 / 200$ (infeasible) & 1.553 & 0.0127 & 0.8059 & 8.042 \\
mirror-FD (4-family) & Fixed-$k$ expanded box & $4.00 / 0.95$ & $200 / 200$ (feasible) & 1.587 & 0.0000 & 0.7993 & 7.987 \\
FD-FD-FD-FD (8-indep.) & Fixed-$k$ expanded box & $4.00 / 0.95$ & $0 / 200$ (infeasible) & 1.720 & 0.2869 & 0.9344 & 8.662 \\
mirror-FD (8-indep.) & \cell{Full-matrix\\expanded box} & $3.6\text{--}4.2 / 0.8\text{--}1.15$ & \cell{$24 / 35$ skeletons\\feasible} & 1.547 & 0.0000 & 0.7614 & 7.438 \\
FD-FD-FD-FD (8-indep.) & Wide-domain Powell & $3.5\text{--}4.3 / 0.8\text{--}1.2$ & 0 feasible (dev.\ $< 0.4\%$) & --- & 0.0764 & --- & --- \\
FD-DF-DF-FD (8-indep.) & Wide-domain Powell & $3.5\text{--}4.3 / 0.8\text{--}1.2$ & 0 feasible (dev.\ $< 0.2\%$) & --- & 0.3149 & --- & --- \\
FD-DF-FD-DF (8-indep.) & Wide-domain Powell & $3.5\text{--}4.3 / 0.8\text{--}1.2$ & 0 feasible (dev.\ $< 0.3\%$) & --- & 0.3698 & --- & --- \\
FD-DF-FD-DF (4-family) & Wide-domain Powell & $3.5\text{--}4.3 / 0.8\text{--}1.2$ & 0 feasible (dev.\ $< 0.5\%$) & --- & 0.7102 & --- & --- \\
\end{tabular}
\end{ruledtabular}}
\end{table*}

\newpage
\bibliography{references}

\end{document}